\pdfoutput=1
\documentclass[10pt,journal]{IEEEtran}
\newif\ifarxivedition
\arxiveditiontrue
\usepackage[T1]{fontenc}
\usepackage{graphicx}
\usepackage{amsmath,amssymb}
\usepackage[table]{xcolor}
\usepackage{booktabs}
\usepackage{float}
\usepackage{algorithm}
\usepackage{algpseudocode}
\usepackage{multirow}
\usepackage{array}
\usepackage{url}
\usepackage[nocompress]{cite}
\usepackage[hidelinks]{hyperref}
\hypersetup{
    pdftitle={AFTER: Intrinsic Alignment Feedback for Robust and Alignment-Aware Text-to-Speech},
    pdfauthor={Hankun Wang, Borui Zhang, Bohan Li, Zhihan Li, Yiwei Guo, and Kai Yu},
    bookmarksopen=true,
    bookmarksnumbered=true,
    pdfstartview=FitH
}
\definecolor{methodshade}{HTML}{F0F2FA}
\makeatletter
\newcommand{\methodband}[1]{\multispan{#1}{\color{methodshade}%
    \leaders\hrule height 0pt depth \dimexpr\ht\@arstrutbox+\dp\@arstrutbox\relax\hfill}\cr
    \noalign{\vskip-\dimexpr\ht\@arstrutbox+\dp\@arstrutbox\relax}}
\newcommand{\groupmethodband}[1]{\omit &\methodband{#1}}
\newcommand{\runinbreak}{\leavevmode\par\nobreak\@nobreaktrue}
\providecommand*{\toclevel@algorithm}{0}
\makeatother
\newlength{\tabnumwidth}
\newcommand{\tabnum}[2]{\begingroup\settowidth{\tabnumwidth}{#1}\makebox[\tabnumwidth][r]{#2}\endgroup}

\begin{document}
\bstctlcite{IEEEexample:BSTcontrol}
\raggedbottom
\widowpenalty=10000
\clubpenalty=10000
\setlength{\emergencystretch}{1em}
\setlength{\textfloatsep}{8pt plus 2pt minus 2pt}
\setlength{\dbltextfloatsep}{8pt plus 2pt minus 2pt}
\setlength{\floatsep}{7pt plus 2pt minus 2pt}
\setlength{\abovecaptionskip}{3pt}
\makeatletter
\def\@IEEEfigurecaptionsepspace{\vskip -1.5pt\relax}
\def\@IEEEtablecaptionsepspace{\vskip 1pt\relax}
\makeatother

\title{AFTER: Intrinsic Alignment Feedback for Robust and Alignment-Aware Text-to-Speech}

\author{Hankun~Wang\textsuperscript{*}, Borui~Zhang\textsuperscript{*}, Bohan~Li, Zhihan~Li, Yiwei~Guo, and Kai~Yu%
\thanks{\textsuperscript{*}Primary contributors. Corresponding author: Kai Yu.}%
\thanks{The authors are with X-LANCE Lab, MoE Key Lab of Artificial Intelligence, Shanghai Jiao Tong University, Shanghai, China, and also with Jiangsu Key Lab of Language Computing, Suzhou, China.}%
\thanks{E-mail: \mbox{wanghankun@sjtu.edu.cn}, \mbox{kai.yu@sjtu.edu.cn}.}%
\thanks{Code and demos are available at \url{https://x-lance.github.io/AFTER/}.}%
\ifarxivedition\else\thanks{The authors declare no conflicts of interest.}\fi%
}

\maketitle

\begin{abstract}

Autoregressive (AR) text-to-speech (TTS) models can stream high-quality speech, making them attractive for full-duplex dialogue.
However, adapting these models for full-duplex systems poses two challenges.
The model must reliably synthesize difficult or long responses, and the dialogue system must know how much of a reply was spoken before an interruption.
Addressing both challenges through model retraining or fine-tuning is costly, yet a pretrained TTS model's attention already encodes the correspondence between text and speech.
We propose AFTER, a framework that uses this intrinsic alignment feedback for robust and alignment-aware synthesis while keeping the pretrained model frozen.
We fit a Gaussian mixture hidden Markov model to each head's attention to infer its alignment state during synthesis.
In Attention-Constrained Inference 2 (ACI 2), these states guide soft masks that preserve each selected head's characteristic attention pattern and are applied efficiently within fused attention kernels.
A lightweight calibrator reuses the same states to estimate text--speech alignment.
Experiments with ACI 2 across four AR TTS families show relative recognition-error reductions of up to 45.3\% for both English and Chinese on challenging and long inputs compared with unconstrained decoding, while preserving speaker similarity and predicted speech quality.
Moreover, alignment calibration enables multiple TTS models to recover word and character boundaries both offline and online, achieving alignment accuracy comparable to dedicated forced aligners.
Together, these results show that intrinsic alignment feedback can turn pretrained AR TTS models into reliable, interruption-aware backbones for full-duplex spoken dialogue.

\end{abstract}


\section{Introduction}

Decoder-only autoregressive (AR) text-to-speech (TTS) models combine high-fidelity speech generation with causal decoding suited to streaming synthesis~\cite{wang2023valle,hu2026qwen3tts,zeghidour2025dsm,casanova2026voicechattts}.
Streaming speech generation also underpins full-duplex dialogue systems that listen and speak concurrently, including Moshi~\cite{defossez2024moshi} and NemotronLabs VoiceChat~\cite{balam2026voicechat}.
Recent systems have advanced this paradigm through larger models and training corpora spanning millions of hours, achieving high speech quality across various languages and styles~\cite{hu2026qwen3tts,du2025cosyvoice3,zhou2026voxcpm2,lian2026dotstts}.
However, two challenges remain.
The first is \textit{synthesis robustness}: on difficult or long texts, even large-scale models still suffer from word omissions, repetitions, and premature termination~\cite{wang2024aci,wang2026laci,wang2025mgmomni}.
The second is \textit{synthesis progress tracking}: knowing which part of the target text is currently being spoken during streaming generation.
Without this capability, the dialogue system cannot determine how much of its reply it has already spoken when a user interrupts~\cite{liu2026nativecursor,balam2026voicechat,wang2026pace,zhou2026selflistening}.
This can create a mismatch between what the system assumes it has communicated and what the user actually heard.

\begin{figure}[!t]
\centering
\includegraphics[width=\columnwidth]{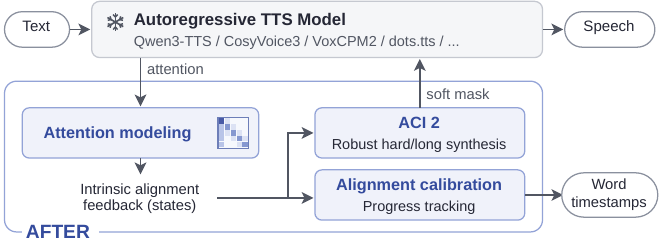}
\par\vspace{-4pt}
\caption{Overview of AFTER.
Attention modeling infers alignment states from a pretrained TTS model.
Attention-Constrained Inference 2 (ACI 2) uses these states to guide decoding, while alignment calibration uses them to track synthesis progress.}
\label{fig:after-overview}
\end{figure}

To improve synthesis robustness, ELLA-V~\cite{song2025ella} and RALL-E~\cite{xin2024ralle} use phoneme-level alignments during training to help the synthesizer follow the input text.
However, obtaining reliable alignments at scale and training a large TTS model from scratch are both costly, while fine-tuning on a narrow dataset can degrade generalization.
Consequently, alignment-supervised training has rarely been adopted in recent large-scale TTS systems~\cite{hu2026qwen3tts,zhou2026voxcpm2,lian2026dotstts}.
Attention-Constrained Inference (ACI)~\cite{wang2024aci} instead uses the pretrained model's own attention during inference, constraining selected heads to attend within a window around an inferred text position.
However, a hard window can suppress attention to parts of the text that a head relies on during correct synthesis~\cite{wang2026laci,zhou2026aligndpo}.
Localized Attention-Constrained Inference (LACI)~\cite{wang2026laci} mitigates this by intervening only upon detecting an error, rolling back and regenerating the affected passage.
Nevertheless, LACI still uses that hard window during recovery and requires enough buffered audio to complete the repair before playback.

To support synthesis progress tracking, a dialogue system can pair the TTS model with an external forced aligner.
However, conventional aligners~\cite{mcauliffe2017mfa,shi2026qwen3asr} require complete utterances and cannot provide streaming updates, while waiting for waveform generation further delays feedback.
Moreover, deploying a separate model complicates system integration and adds inference overhead.

To address these two challenges, we propose AFTER, a framework that uses intrinsic \textbf{a}lignment \textbf{f}eedback to make pretrained AR TTS models \textbf{t}ext-alignment-aware, \textbf{e}fficient, and \textbf{r}obust.
As shown in Fig.~\mbox{\ref{fig:after-overview}}, it combines attention modeling, Attention-Constrained Inference 2 (ACI 2), and alignment calibration while keeping the TTS backbone frozen.

The core idea behind AFTER is that although a pretrained AR TTS model receives no explicit alignment supervision, its internal speech-to-text attention already reflects where synthesis is in the input text.
Because the true alignment position is unobserved while each head's attention distribution is directly observable, we treat each head's text position as a latent alignment state and infer it from the observed attention as intrinsic alignment feedback.
However, attention patterns vary widely across the heads of a large decoder-only TTS model, making it nontrivial to identify which heads carry reliable alignment signals.
To characterize how each head distributes attention given its latent state, we fit a Gaussian mixture hidden Markov model (GMM-HMM) to each head's attention on paired text and speech.
The fitted patterns help us identify alignment heads and infer their alignment states during synthesis.
For synthesis robustness, ACI 2 uses each selected head's inferred alignment state to look up its fitted attention distribution and build a soft mask over text positions.
This mask downweights unlikely positions while preserving relative weights among high-probability ones, avoiding the attention suppression of a hard window without requiring alignment labels or model updates.
Integrating this control into a fused attention kernel avoids materializing the full attention matrix, enabling efficient large-scale serving.
For synthesis progress tracking, the same inferred alignment states already provide a coarse online estimate of text progress without extra modules.
To obtain precise physical text--speech alignment both offline and online, we keep the TTS model and fitted GMM-HMMs frozen and train only a lightweight alignment calibrator on a small set of aligned text--speech pairs.

We evaluate AFTER on various AR TTS models with discrete or continuous speech representations, including Qwen3-TTS~\cite{hu2026qwen3tts}, CosyVoice3~\cite{du2025cosyvoice3}, VoxCPM2~\cite{zhou2026voxcpm2}, and dots.tts~\cite{lian2026dotstts}, using challenging and long texts.
ACI 2 improves content accuracy over unconstrained (raw) decoding, ACI, and LACI while preserving speaker similarity and predicted speech quality.
Equipped with the lightweight alignment calibrator, multiple TTS models achieve alignment accuracy on par with dedicated forced aligners.
Together, these capabilities make AFTER a practical way to adapt pretrained TTS models for full-duplex dialogue systems that require both robust synthesis and progress tracking.
The contributions of the AFTER framework are summarized as follows.

\begin{itemize}
\item \textbf{Attention modeling for pretrained TTS models.} Our GMM-HMM characterizes each head's attention pattern, extracting intrinsic alignment feedback without alignment labels or model retraining.
\item \textbf{ACI 2 for robust synthesis.} ACI 2 improves synthesis robustness while preserving the attention patterns that support correct generation.
Integration with an efficient attention backend makes this control practical for large-scale serving.
\item \textbf{Alignment calibration for synthesis progress tracking.} A lightweight calibrator maps the inferred alignment states to physical timestamps, enabling both offline forced alignment and online progress tracking directly from the TTS backbone.
\end{itemize}

\section{Related Work}
\label{sec:prior}

\subsection[Improving Synthesis Robustness During Training]{Improving Synthesis Robustness During Training}
\label{sec:prior_alignment_heads}

In AR TTS synthesis, an error in one decoding step can change the inputs to later steps, leading to repeated or omitted words.
VALL-E~\cite{wang2023valle} introduced decoder-only AR language modeling over neural codec tokens for zero-shot TTS.
It improved speech naturalness and speaker similarity but could still repeat or omit words~\cite{wang2023valle,wang2024aci}.
To reduce these errors, several methods strengthen the correspondence between text and speech during training.
ELLA-V~\cite{song2025ella}, VALL-E R~\cite{han2024vall}, and RALL-E~\cite{xin2024ralle} use externally aligned phonemes during training to associate the speech being generated with its position in the text, much as phoneme durations guide text expansion in non-autoregressive TTS~\cite{ren2021fastspeech2}.
Other methods learn alignment internally without external phoneme aligners, using monotonic cross-attention losses~\cite{neekhara2024monotonic} or explicit text-progression modeling~\cite{battenberg2025robust} in encoder--decoder TTS, or fine-tuning selected heads with stepwise monotonic attention~\cite{zhang2025monotonic} and automatic speech recognition (ASR)-aligned local reinforcement learning~\cite{liu2026loca} in decoder-only TTS.
However, all these approaches require training or fine-tuning the TTS model.
To improve synthesis robustness without updating the pretrained TTS model, AFTER models each head's intrinsic attention patterns from unaligned text--speech pairs for inference-time control, requiring no phoneme or word boundaries.

\subsection[Improving Synthesis Robustness During Decoding]{Improving Synthesis Robustness During Decoding}
\label{sec:prior_inference_control}

In earlier encoder--decoder AR TTS models, local attention windows helped stabilize decoding~\cite{ping2018deepvoice3,zhang2018forward}.
For decoder-only TTS models, ACI~\cite{wang2024aci} identifies self-attention heads whose speech-to-text attention exhibits a monotonic alignment pattern and confines their attention to a hard moving window during decoding.
This makes alignment control possible with a frozen TTS model, but the window can suppress useful attention outside its boundaries~\cite{wang2026laci,zhou2026aligndpo}.
LACI~\cite{wang2026laci} intervenes only when it detects a failure, rolling back to the error and applying ACI's hard window during regeneration.
However, repairing a passage before playback requires sufficient audio buffering, which limits low-latency streaming, and regeneration still relies on the same hard window.
Beyond attention masking, other inference-time methods improve robustness at the chunk or logit level, such as context preservation across chunks~\cite{ghosh2026magpielf} and contrastive decoding~\cite{liu2026eccd}.
Unlike ACI and LACI's hard windows, AFTER's ACI 2 uses each head's fitted GMM-HMM distribution to build a soft mask in single-pass decoding, improving robustness without rollback buffering while preserving attention outside a narrow window.

\subsection[Speech Alignment and Synthesis Progress Tracking]{Speech Alignment and Synthesis Progress Tracking}
\label{sec:prior_physical_alignment}

Beyond synthesis robustness, streaming and full-duplex dialogue systems require knowing how far speech generation has progressed through the planned text~\cite{defossez2024moshi,zeghidour2025dsm,casanova2026voicechattts,balam2026voicechat}.
In full-duplex voice dialogue, handling user barge-in requires knowing how much of the planned response has actually been played so that dialogue context stays grounded in what the user heard~\cite{wang2026pace}.
Conventional forced aligners~\cite{mcauliffe2017mfa,huang2024ctc,shi2026qwen3asr,bain2023whisperx} recover timestamps from rendered waveforms and transcripts, which typically requires complete utterances and adds rendering delay and model overhead.
An alternative is to build progress tracking directly into the speech model through self-listening mechanisms, which requires modifying the model architecture and additional training~\cite{zhou2026selflistening}.
X2-NativeCursor~\cite{liu2026nativecursor} avoids waiting for waveform synthesis by tracking progress from discrete codec tokens, but it still relies on the sampled token sequence and requires a separately trained text--speech matcher.
AFTER avoids a separate external aligner or standalone text--speech matcher by reusing the per-head intrinsic alignment states inferred from the TTS model's own attention.
These inferred states already provide a coarse online estimate of text progress without extra modules, and a lightweight calibrator maps them to precise physical alignment both offline and online.

\begin{figure*}[!t]
\centering
\includegraphics[width=\linewidth]{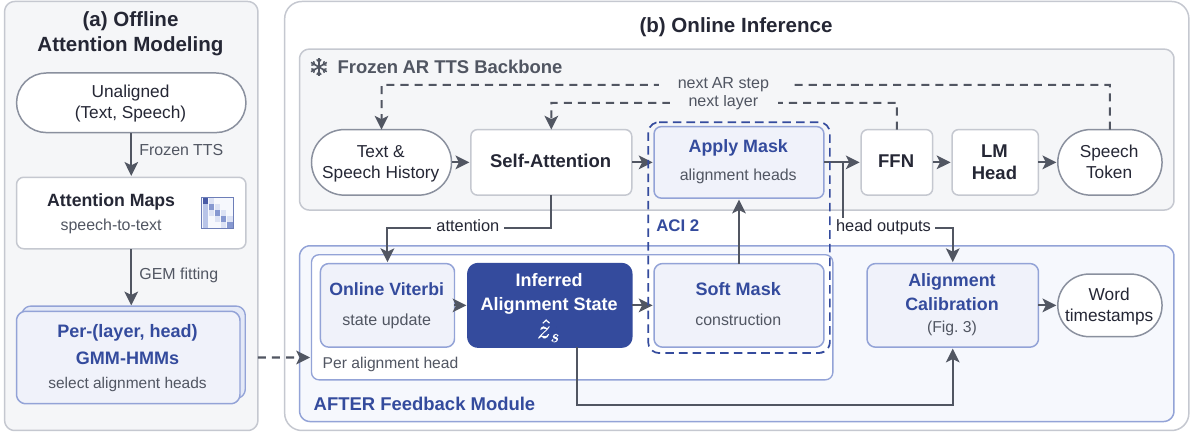}
\caption{Offline attention modeling and online inference workflow of AFTER.
(a) Offline attention modeling fits a per-head GMM-HMM to speech-to-text attention maps extracted from a frozen TTS model on unaligned text--speech pairs and selects reliable alignment heads.
(b) During online inference, each selected head updates its inferred alignment state $\hat{z}_s$ via online Viterbi inference.
ACI 2 then converts $\hat{z}_s$ into a soft attention mask fed back into the TTS backbone, while alignment calibration (Fig.~\ref{fig:alignment-calibration}) combines the inferred states and head outputs to predict text-unit timestamps.}
\label{fig:aci2-inference}
\end{figure*}

\section{Method: AFTER}
\label{sec:method}

AFTER extracts intrinsic alignment feedback from a pretrained AR TTS model and reuses it for both robust decoding and synthesis progress tracking.
After introducing notation and hidden Markov model (HMM) background in Section~\mbox{\ref{sec:preliminaries}}, we model each head's speech-to-text attention with a GMM-HMM in Section~\mbox{\ref{sec:fit-modeling}} to infer a monotonic path through the text.
In Section~\mbox{\ref{sec:aci2}}, ACI 2 feeds each selected head's inferred alignment state back into decoding through a soft mask that attenuates attention at text positions where the head's fitted pattern assigns little mass.
In Section~\mbox{\ref{sec:alignment-calibration}}, a lightweight calibrator combines the same inferred alignment states with head outputs to map them onto physical text--speech alignment.

\subsection{Preliminaries}
\label{sec:preliminaries}

\paragraph{Notation}

Let $\boldsymbol x=[x_1,\ldots,x_T]$ denote the input text sequence, where $T$ is the number of text tokens and $x_t$ is the token at text position $t$.
Let $\boldsymbol y=[y_1,\ldots,y_S]$ denote the corresponding speech sequence, where $S$ is the number of speech tokens and $y_s$ is the token at speech step $s$.
Speech tokens can be discrete codec tokens~\cite{wang2023valle} or continuous latent patches~\cite{zhou2026voxcpm2,lian2026dotstts}.
We here consider speech tokens generated autoregressively after the complete target text, forming the concatenated sequence $[x_1,x_2,\ldots,x_T,y_1,y_2,\ldots,y_S]$.\footnote{Appendix~\ref{app:fit-layouts} presents the more general framework for streaming text input with interleaved text and speech tokens.}
Let $H$ be the total number of attention heads across all layers, indexed by $h\in\{1,\ldots,H\}$.
When distinguishing heads, we attach the superscript $[h]$ and omit it when considering an arbitrary fixed head (Table~\ref{tab:notation} in the appendix summarizes the main notation).
For an arbitrary fixed head and utterance, let $\boldsymbol{R}\in \mathbb{R}^{(T+S)\times(T+S)}$ denote the full pre-softmax self-attention logit matrix over the concatenated sequence, with entries $R_{i,j}$.
Normalizing the speech-to-text logits over the $T$ text keys gives the speech-to-text attention matrix $\boldsymbol{A}\in [0,1]^{S\times T}$ with entries $A_{s,t} = \exp(R_{T+s,t}) / \sum_{u=1}^{T}\exp(R_{T+s,u})$, where each row $\boldsymbol{a}_s=[A_{s,1},\ldots,A_{s,T}]$ forms a categorical distribution over the $T$ text positions.

\paragraph{Hidden Markov models}

An HMM~\cite{baum1966statistical,rabiner1989tutorial} models an observation sequence $\boldsymbol O=[O_1,\ldots,O_S]$ together with a discrete latent state sequence $\boldsymbol z=[z_1,\ldots,z_S]$, where each observation $O_s$ can be a scalar or a structured object such as an attention distribution.
Its joint distribution factorizes as
\begin{equation}
p(\boldsymbol O,\boldsymbol z) = p(z_1)\prod_{s=2}^{S}p(z_s\mid z_{s-1})\prod_{s=1}^{S}p(O_s\mid z_s),
\label{eq:hmm-factorization}
\end{equation}
where $p(z_1)$ is the initial state distribution, $p(z_s\mid z_{s-1})$ is the transition probability, and $p(O_s\mid z_s)$ is the emission probability.
Standard HMM inference provides the two operations used in AFTER~\cite{rabiner1989tutorial}.
During offline attention modeling (Section~\ref{sec:fit-modeling}), the forward--backward algorithm computes each latent state's posterior marginal given the complete observation sequence.
For path decoding, online attention control, and alignment calibration (Sections~\ref{sec:fit-modeling}--\ref{sec:alignment-calibration}), the Viterbi algorithm finds the highest-scoring latent state sequence, either offline via backtracking or online step by step.

\subsection{Attention Modeling}
\label{sec:fit-modeling}

Without ground-truth alignment labels, the text position that each head attends to at speech step $s$ is unobserved, whereas its speech-to-text attention row $\boldsymbol a_s$ is directly observable.
We therefore formulate speech-to-text \textit{attention alignment} as a latent-state inference problem and fit a separate HMM to each head's attention observations $\boldsymbol A$.
The resulting monotonic alignment states provide the intrinsic feedback shared by both inference control (Section~\ref{sec:aci2}) and alignment calibration (Section~\ref{sec:alignment-calibration}).

\paragraph{Latent alignment states and complete paths}
We refer to the latent state $z_{s}\in\{1,\ldots,T\}$ as a head's \textit{intrinsic alignment state}, indicating the text position suggested for speech token $y_s$: state $t$ corresponds to $x_t$.
A latent alignment path $\boldsymbol z=[z_{1},\ldots,z_{S}]\in\{1,\ldots,T\}^{S}$ has one state per speech token, hence length $S$.
For simplicity, we assume $S\ge T\ge 1$ and consider complete paths that start at $1$, end at $T$, and stay at the current text position or advance by one token per speech step:\footnote{Appendix~\ref{app:fit-layouts} extends the formulation to larger state advances.}
\begin{equation}
\begin{split}
    \mathcal P_{S,T}=\big\{\boldsymbol z:\;&z_{1}=1,\ z_{S}=T,\\
    &z_{s}-z_{s-1}\in\{0,1\},\ s=2,\ldots,S\big\}.
\end{split}
\label{eq:fit-paths}
\end{equation}
We denote the stay and advance transition probabilities by $\rho(0)>0$ and $\rho(1)>0$ with $\rho(0)+\rho(1)=1$, and assign zero probability to all other state increments.
Our goal is to identify the valid latent alignment path that best explains the observed attention $\boldsymbol A$.

\paragraph{Observed attention distributions}
ACI~\cite{wang2024aci} summarizes the attention at speech step $s$ by the attention-weighted mean text position $\sum_{t=1}^T tA_{s,t}$.
Under this HMM framework, ACI's alignment objective is equivalent to treating this mean position as a scalar observation emitted from a single Gaussian distribution $\mathcal N(z_s,\sigma^2)$ with fixed variance $\sigma^2>0$ (see Appendix~\ref{app:fit-aci} for the derivation).
However, representing an attention row only by its mean obscures multi-modal peaks as well as attention sinks---phenomena where attention mass persistently anchors at the beginning and end of the text~\cite{xiao2024streamingllm}.
For example, equal attention mass at the two ends gives a mean at the middle, even when the model assigns negligible attention there.
In this paper, we retain this information by taking the entire text attention row $\boldsymbol a_{s}\in[0,1]^T$, with $\sum_{t=1}^{T}A_{s,t}=1$, as the \textit{observation} at speech step $s$.

\paragraph{Reference attention distributions}
To infer the intrinsic alignment state $z$ from an observed attention row $\boldsymbol a_s$, we characterize what categorical distribution over the $T$ text positions a head is expected to produce at state $z$, which we call its \textit{reference attention distribution} $q(\cdot;z,T)$.
Empirically, an alignment-bearing head's speech-to-text attention combines a peak that advances across text tokens with possible stationary attention sinks near the beginning or end of the text.
To capture both patterns, we parameterize $q(\cdot;z,T)$ with a three-component Gaussian mixture model (GMM) indexed by $k\in\{0,1,2\}$.
Component $k=0$ is the \textit{moving component}, whose center $\mu_0(z,T)$ follows the latent text position $z$.
Components $k=1,2$ are two \textit{stationary components} whose centers $\mu_1$ and $\mu_2(T)$ sit at fixed offsets from the beginning and end of the text, respectively.
Because each component must assign probabilities over the $T$ discrete text positions, we evaluate a Gaussian density with center $\mu$ and variance $\sigma^2$ at each integer token index $t$ and normalize over all $T$ positions to form a categorical distribution:
\begin{equation}
    G(t;\mu,\sigma^2,T)=
    \frac{\mathcal N(t;\mu,\sigma^2)}
         {\sum_{j=1}^T\mathcal N(j;\mu,\sigma^2)}.
\end{equation}
In practice, the moving component uses separate left and right variance parameters $\sigma_{0,L}^2$ and $\sigma_{0,R}^2$ to account for asymmetric attention patterns (see Appendix~\ref{app:fit-parameters} for the exact definition), though for simplicity here we denote the pair by $\sigma_0^2$.
Weighting the three component masses by $\pi_k\ge 0$ ($\sum_{k=0}^{2}\pi_k=1$) yields the reference attention distribution $q(\cdot;z,T)$:
\begin{align}
q(t;z,T)={}&\pi_0 G(t;\mu_0(z,T),\sigma_0^2,T)\label{eq:fit-mixture}\\
&+\pi_1 G(t;\mu_1,\sigma_1^2,T)+\pi_2 G(t;\mu_2(T),\sigma_2^2,T).\notag
\end{align}

\paragraph{Emission scores}
Both the observed row $\boldsymbol a_{s}$ and the reference distribution $q(\cdot;z,T)$ are categorical distributions over the same text positions.
We therefore measure their agreement using Kullback--Leibler (KL) divergence~\cite{kullback1951information}, replacing the log emission term $\log p(O_s\mid z_s)$ associated with Eq.~\eqref{eq:hmm-factorization} with
\begin{equation}
    e_{s}(z):=-D_{\mathrm{KL}}\!\left(q(\cdot;z,T)\,\Vert\,\boldsymbol a_{s}\right).
\label{eq:fit-emission}
\end{equation}
Here $D_{\mathrm{KL}}$ denotes KL divergence, evaluated with a small probability floor on $\boldsymbol a_s$ for numerical stability.
We collect the emission scores for all $T$ states in the vector ${\boldsymbol e_s=[e_{s}(1),\ldots,e_{s}(T)]}$.
We use reverse KL, placing the reference distribution $q$ as the first argument, because its mode-seeking behavior penalizes reference mass at positions receiving little attention, favoring states whose reference distribution has peaks supported by the observed attention.
Combining these emission scores with log transition probabilities gives the Viterbi recursion
\begin{equation}
    v_s(z)=e_s(z)+\max_{m\in\{0,1\}}\bigl[v_{s-1}(z-m)+\log\rho(m)\bigr],\; s\ge2.
\label{eq:fit-viterbi}
\end{equation}
Here $v_s(z)$ is the highest score of an admissible prefix path ending at text position $z$ after $s$ speech steps, and $\boldsymbol v_s=[v_s(1),\ldots,v_s(T)]$ collects the scores over candidate states, initialized with $v_1(1)=e_1(1)$ and $v_1(z)=-\infty$ for $z>1$, with the boundary convention $v_s(0)=-\infty$.
Backtracking from the required final state gives the best complete path, termed the offline Viterbi path (Appendix~\ref{app:fit-inference}).

\paragraph{Estimating each head's HMM parameters}
As illustrated in Fig.~\ref{fig:aci2-inference}(a), we collect attention maps from paired text--speech examples using teacher-forced forward passes through the TTS model, then fit a separate parameter set for each head at each layer using generalized expectation--maximization (GEM)~\cite{dempster1977maximum}.
Let $n\in\{1,\ldots,N\}$ index the HMM fitting utterances, with text length $T^{(n)}$ and speech length $S^{(n)}$, and let $\boldsymbol\theta$ denote the mixture and transition parameters of the fixed head (Eq.~\eqref{eq:fit-parameters} in Appendix~\ref{app:fit-parameters}).
For utterance $n$, $\boldsymbol A^{(n)}=[A_{s,t}^{(n)}]_{s=1,t=1}^{S^{(n)},T^{(n)}}$ and $\boldsymbol a_s^{(n)}=[A_{s,1}^{(n)},\ldots,A_{s,T^{(n)}}^{(n)}]$.
Let $C=\sum_{n=1}^{N}S^{(n)}$ be the total number of observed attention rows for this head.
In the E-step, the forward--backward algorithm computes $\gamma_{s,z}^{(n)}$, the posterior probability of state $z$ at speech step $s$ given $\boldsymbol A^{(n)}$ under the current parameters.
In the M-step, with these posteriors fixed, the mixture update reduces
\begin{equation}
    L_{\mathrm M}(\boldsymbol\theta)=\tfrac1C\!\sum_{n,s,z}\gamma_{s,z}^{(n)} D_{\mathrm{KL}}\!\bigl(q(\cdot;z,T^{(n)})\Vert\boldsymbol a_s^{(n)}\bigr)+\operatorname{Reg}(\boldsymbol\theta),
\label{eq:fit-update}
\end{equation}
where $\operatorname{Reg}(\boldsymbol\theta)$ applies quadratic regularization to the Gaussian location and scale parameters to prevent large parameter drift and overly diffuse components.
Transition probabilities are updated from expected transition counts under the same path posteriors.
We accept updates that do not increase the regularized fitting objective
\begin{equation}
    \mathcal L_{\mathrm{HMM}}(\boldsymbol\theta)=-\frac1C\sum_n\log K(\boldsymbol A^{(n)};\boldsymbol\theta)+\operatorname{Reg}(\boldsymbol\theta),
\label{eq:fit-training-objective}
\end{equation}
where $K(\boldsymbol A^{(n)};\boldsymbol\theta)$ is the partition function summing exponentiated scores over all admissible paths for utterance $n$, defining a log-linear conditional path distribution.
Stopping is evaluated independently for each head.
Appendix~\ref{app:fit-optimization} details the GEM optimization.

\paragraph{Evaluating the fit and selecting alignment heads}
From the fitted heads, we select those whose attention shows a consistent diagonal pattern as \textit{alignment heads}.
Specifically, using a held-out validation set of text--speech pairs, we select heads that have a high-weight, concentrated moving component and are well described by the fitted model.
We form a candidate set using hard thresholds on the moving component's mixture weight $\pi_{0}^{[h]}$ and its mean variance $\tfrac12[(\sigma_{0,L}^{[h]})^2+(\sigma_{0,R}^{[h]})^2]$.
For each candidate, we decode the offline Viterbi path on validation utterances and rank heads by the average squared Hellinger distance~\cite{hellinger1909neue} (bounded and symmetric across heads) between observed and reference distributions along that path.
For each TTS model, we retain the top-ranking heads for attention-constrained inference and alignment calibration, selecting the head count for synthesis on a held-out development set (Section~\ref{sec:experiments}).
Appendix~\ref{app:fit-selection} details the filtering and ranking procedure.

\subsection{Attention-Constrained Inference 2}
\label{sec:aci2}

To improve synthesis robustness, ACI 2 uses each alignment head's fitted GMM-HMM (Section~\ref{sec:fit-modeling}) to infer its intrinsic alignment state online and convert the reference distribution into a soft mask (Fig.~\ref{fig:aci2-inference}(b)).
Multiplying the observed text attention row by this mask and renormalizing downweights unlikely text positions while preserving relative weights among high-probability ones.

\paragraph{Inferring alignment states online}
To infer its current attention alignment, each alignment head independently updates its Viterbi score vector $\boldsymbol v_s$ using Eq.~\eqref{eq:fit-viterbi}.
Without future speech tokens for backtracking, each head causally obtains its \textit{inferred alignment state} as
\begin{equation}
    \hat z_s=\arg\max_{z\in\{1,\ldots,T\}}v_s(z).
\label{eq:aci2-state-selection}
\end{equation}
The successive estimates $[\hat z_1,\ldots,\hat z_s]$ form the online state sequence.
Substituting this state into Eq.~\eqref{eq:fit-mixture} gives the current reference distribution $q(\cdot;\hat z_s,T)$.
This distribution determines a soft mask applied to the same attention row before computing its attention output.
Appendix~\ref{app:aci2-online} details initialization and the extension to streaming text input.

\paragraph{Soft masking from the reference distribution}
Using $q(\cdot;\hat z_s,T)$, we preserve relative weights among high-probability positions and progressively attenuate low-probability ones.
To implement this behavior, we normalize the reference distribution by its maximum probability and map the resulting values to a soft mask with a unit-valued plateau and a positive lower bound:
\begin{equation}
    w_{s,t}
    =(1-\lambda)+\lambda\min\!\left\{
    \frac{q(t;\hat z_s,T)}
    {\tau\max_{1\leq u\leq T}q(u;\hat z_s,T)},\,1
    \right\}.
\label{eq:aci2-soft-mask}
\end{equation}
Here $\boldsymbol w_s=[w_{s,1},\ldots,w_{s,T}]$ is the soft mask with suppression strength $\lambda\in[0,1)$ and plateau threshold $\tau\in(0,1]$.
Positions with $q(t;\hat z_s,T)\ge\tau\max_{u}q(u;\hat z_s,T)$ stay on the unit plateau ($w_{s,t}=1$), while lower-mass positions decay linearly down to $1-\lambda$.
Let $\widetilde{\boldsymbol a}_s=[\widetilde A_{s,1},\ldots,\widetilde A_{s,T}]$ denote the controlled text attention row.
We obtain its entries by applying the mask multiplicatively to the observed text attention row and renormalizing over text positions:
\begin{equation}
    \widetilde A_{s,t}
    =\frac{A_{s,t}w_{s,t}}
    {\sum_{u=1}^{T}A_{s,u}w_{s,u}}.
\label{eq:aci2-controlled-attention}
\end{equation}
Replacing the text attention row $\boldsymbol a_s$ with $\widetilde{\boldsymbol a}_s$ redistributes weights within the text while leaving total text mass and non-text attention weights unchanged (Appendix~\ref{app:aci2-normalization}).

\paragraph{Efficient inference}
Large-scale TTS serving relies on fused attention kernels such as FlashAttention~\cite{dao2022flashattention}, which reduce memory traffic by computing outputs without materializing the full attention matrix.
However, extracting full attention maps externally or recomputing controlled heads in a second pass over the growing speech key--value cache would forfeit this speedup.
Because ACI 2 redistributes weights only within visible text keys while keeping the head's total text attention mass unchanged, the attention contribution from non-text keys does not depend on the control mask.
We therefore fuse control into the attention kernel: uncontrolled heads run standard fused attention once, while each alignment head accumulates non-text history via tiled online softmax, computes visible text-key logits to update its online Viterbi state and soft mask, reweights the text contribution, and merges it with the accumulated non-text output.
This preserves mathematical equivalence to Eq.~\eqref{eq:aci2-controlled-attention} without materializing the full attention matrix or rescanning speech history (Appendix~\ref{app:aci2-backend}).

\subsection{Alignment Calibration}
\label{sec:alignment-calibration}

\begin{figure}[!t]
\centering
\includegraphics[width=\columnwidth]{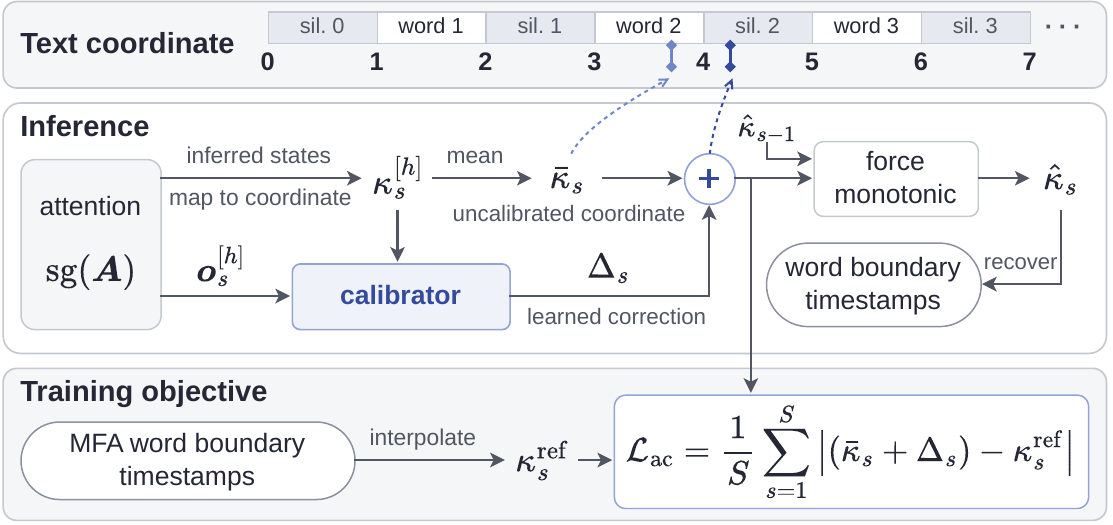}
\caption{Alignment calibration.
The calibrator adds a learned correction $\Delta_s$ to the mean coordinate $\bar\kappa_s$ estimated by the HMMs.
The training objective compares $\bar\kappa_s+\Delta_s$ with the Montreal Forced Aligner (MFA) reference $\kappa_s^{\mathrm{ref}}$, while inference uses the monotonic coordinate $\hat\kappa_s$ to recover boundary timestamps.
Here $\mathrm{sg}(\cdot)$ denotes stop-gradient.}
\label{fig:alignment-calibration}
\end{figure}

The intrinsic alignment used by ACI 2 could also enable the TTS model itself to serve as a forced aligner and estimate text--speech alignment during generation.
Such online alignment enables synthesis progress tracking, helping maintain dialogue state during interruptions and coordinate speaking and listening in full-duplex interaction~\cite{liu2026nativecursor,balam2026voicechat}.
However, the latent states $z_s^{[h]}$ are inferred independently for each head to explain its attention patterns over model text tokens.
Individual heads can lead or lag the spoken audio by head-specific offsets, and their token-level states do not explicitly represent silent intervals between spoken units.
Forced alignment and progress tracking therefore require calibrating these internal signals to physical text--speech alignment (Fig.~\ref{fig:alignment-calibration}).

\paragraph{A continuous alignment coordinate}
Conventional forced alignment assigns timestamps to discrete text units, whereas AR TTS advances one speech step at a time.
To align the two granularities, we represent synthesis progress as a continuous text coordinate at each speech step, which converts directly from reference unit timestamps for supervision and back into unit timestamps during decoding.
Let $T'$ denote the number of text units at the chosen alignment granularity, distinct from the $T$ model text tokens.
Audio onset and completion lie at $0$ and $2T'+1$.
Between them, each unit $t'\in\{1,\ldots,T'\}$ spans $[2t'-1,2t']$, while $[0,1]$ and $[2t',2t'+1]$ represent leading, inter-unit, and trailing gaps including silence.
This defines a continuous alignment coordinate $\kappa\in[0,2T'+1]$ over spoken units and their gaps.
For fair comparison across TTS models with different text tokenizers, we define the $T'$ alignment units at a language-standard granularity (English words and Chinese characters).

\paragraph{Residual calibration formulation}
For each selected alignment head $h$ (Section~\ref{sec:fit-modeling}), the Viterbi algorithm decodes an alignment state (a text token position) from the head's attention observations.
Mapping each decoded state onto the $T'$ alignment units gives head $h$'s coordinate $\kappa_s^{[h]}$.
During calibration, the TTS model and fitted HMMs remain frozen.
Let $\boldsymbol o_s^{[h]}$ denote the head output of head $h$ at step $s$ (the attention-weighted value vector before the output projection), which carries local acoustic and pause cues complementary to the coarse alignment states.
A per-head encoder projects each $\boldsymbol o_s^{[h]}$, and concatenating these embeddings with $\kappa_s^{[h]}$ across the selected heads yields the calibrator input $\boldsymbol u_s$.
Let $\bar\kappa_s$ denote the mean of $\kappa_s^{[h]}$ across the selected heads at speech step $s$, which serves as a coarse uncalibrated position estimate.
The calibrator predicts a scalar residual correction $\Delta_s$ to refine this mean to $\bar\kappa_s+\Delta_s$.
For supervision, we map Montreal Forced Aligner (MFA)~\cite{mcauliffe2017mfa} unit boundaries to their integer coordinates and linearly interpolate them to obtain the reference $\kappa_s^{\mathrm{ref}}$ at the end of each speech step $s$.
We minimize the $\ell_1$ calibration loss $\mathcal L_{\mathrm{ac}}$:
\begin{equation}
\mathcal L_{\mathrm{ac}}
=\frac{1}{S}\sum_{s=1}^{S}
\left|(\bar\kappa_s+\Delta_s)-\kappa_s^{\mathrm{ref}}\right|.
\end{equation}
To prevent out-of-range values or backward dips, we clip the corrected coordinate and enforce monotonicity (with $\hat\kappa_0=0$):
\begin{equation}
\hat\kappa_s=\max\bigl\{\hat\kappa_{s-1},
\operatorname{clip}_{[0,\,2T'+1]}(\bar\kappa_s+\Delta_s)\bigr\}.
\label{eq:calibration-coordinate}
\end{equation}
For unit $t'$, we recover its start and end timestamps by interpolating the speech times at which $\hat\kappa_s$ crosses $2t'-1$ and $2t'$, respectively.
The mapping from tokens to words or characters and the recovery of boundary timestamps are detailed in Appendix~\ref{app:calibration}.

\paragraph{Offline and online calibrators}
Offline calibration uses the complete-utterance Viterbi path and passes $\boldsymbol u_{1:S}$ through a lightweight bidirectional long short-term memory (LSTM) network~\cite{hochreiter1997lstm,schuster1997bidirectional} and a two-layer multilayer perceptron (MLP) to predict $\Delta_s$ at each step.
For synthesis progress tracking, online calibration introduces a bounded lookahead of $\omega\ge 0$ speech steps so upcoming frames can disambiguate boundary transitions and pauses ($\omega=0$ uses only observations through step $s$, while $\omega>0$ uses fixed future context).
Specifically, online calibration uses a causal unidirectional LSTM and a two-layer MLP to predict $\Delta_s$ from the prefix $\boldsymbol u_{1:\min(s+\omega,S)}$ built with causal ($\omega=0$) Viterbi states, while computing the uncalibrated coordinate $\bar\kappa_s$ from the fixed-lag Viterbi states backtracked from step $\min(s+\omega,S)$ to $s$, keeping total lookahead bounded to $\omega$ steps.
In both modes, adding $\Delta_s$ to $\bar\kappa_s$ yields the monotonic calibrated coordinate $\hat\kappa_s$ via Eq.~\eqref{eq:calibration-coordinate}, from which physical boundary timestamps are recovered.

\section{Experiments}
\label{sec:experiments}

We evaluate AFTER along its inference pipeline.
We first verify that per-head GMM-HMMs capture intrinsic alignment structure and isolate reliable alignment heads across pretrained TTS models (Section~\ref{sec:exp-fit}).
Building on these heads, we test whether ACI 2 improves synthesis robustness on hard and long texts at negligible inference overhead (Section~\ref{sec:exp-aci2}).
Finally, we examine how accurately calibration converts the inferred alignment states into physical timestamps for offline forced alignment and online progress tracking (Section~\ref{sec:exp-calibration}).

Across all experiments, we evaluate four TTS model families using their officially released checkpoints: Qwen3-TTS-12Hz-Base~\cite{hu2026qwen3tts} at 0.6B and 1.7B, VoxCPM2~\cite{zhou2026voxcpm2}, CosyVoice3-0.5B-2512~\cite{du2025cosyvoice3} and its reinforcement-learning (RL) checkpoint, and dots.tts Base and SOAR~\cite{lian2026dotstts}, where both CosyVoice3 RL and dots.tts SOAR are post-trained variants optimized for synthesis robustness.
We evaluate two text-input modes: full-text and streaming.
Full-text synthesis receives the entire target text before generation begins and is evaluated on all models.
Streaming synthesis receives text incrementally during generation and is evaluated on Qwen3-TTS and CosyVoice3 using their native text--speech scheduling.

\subsection{Attention Modeling}
\label{sec:exp-fit}

\subsubsection{Experimental Setup}
\runinbreak

\paragraph{Data and attention extraction}
For all four TTS model families, we use 1,000 utterances for fitting and 200 for validation in each language, drawn from AISHELL-3~\cite{shi2021aishell3} for Chinese and LibriTTS~\cite{zen2019libritts} for English.
Following Section~\ref{sec:fit-modeling}, we extract speech-to-text attention from teacher-forced passes through each TTS checkpoint and fit a separate GMM-HMM for every attention head.
With streaming text input, each observation and its reference distribution use only the text positions visible at that step, as described in Appendix~\ref{app:fit-layouts}.

\paragraph{Model and optimization}
The Qwen3-TTS and CosyVoice3 backbones produce speech representations at 12.5 and 25~Hz, respectively, and we allow the alignment state to advance by at most one text token per speech step.
VoxCPM2 and dots.tts operate at 6.25~Hz, so each step spans a longer audio interval and we allow advances of up to two text tokens, using the extension in Appendix~\mbox{\ref{app:fit-layouts}}.
The main configurations use the reverse-KL objective in Eq.~\eqref{eq:fit-update}, equal weighting of observation rows, and independent per-head updates, with a budget of 20 outer iterations and three M-step optimization epochs per iteration.

\subsubsection{Results}
\begin{figure}[!t]
\centering
\includegraphics[width=\columnwidth,trim=0 8pt 0 0,clip]{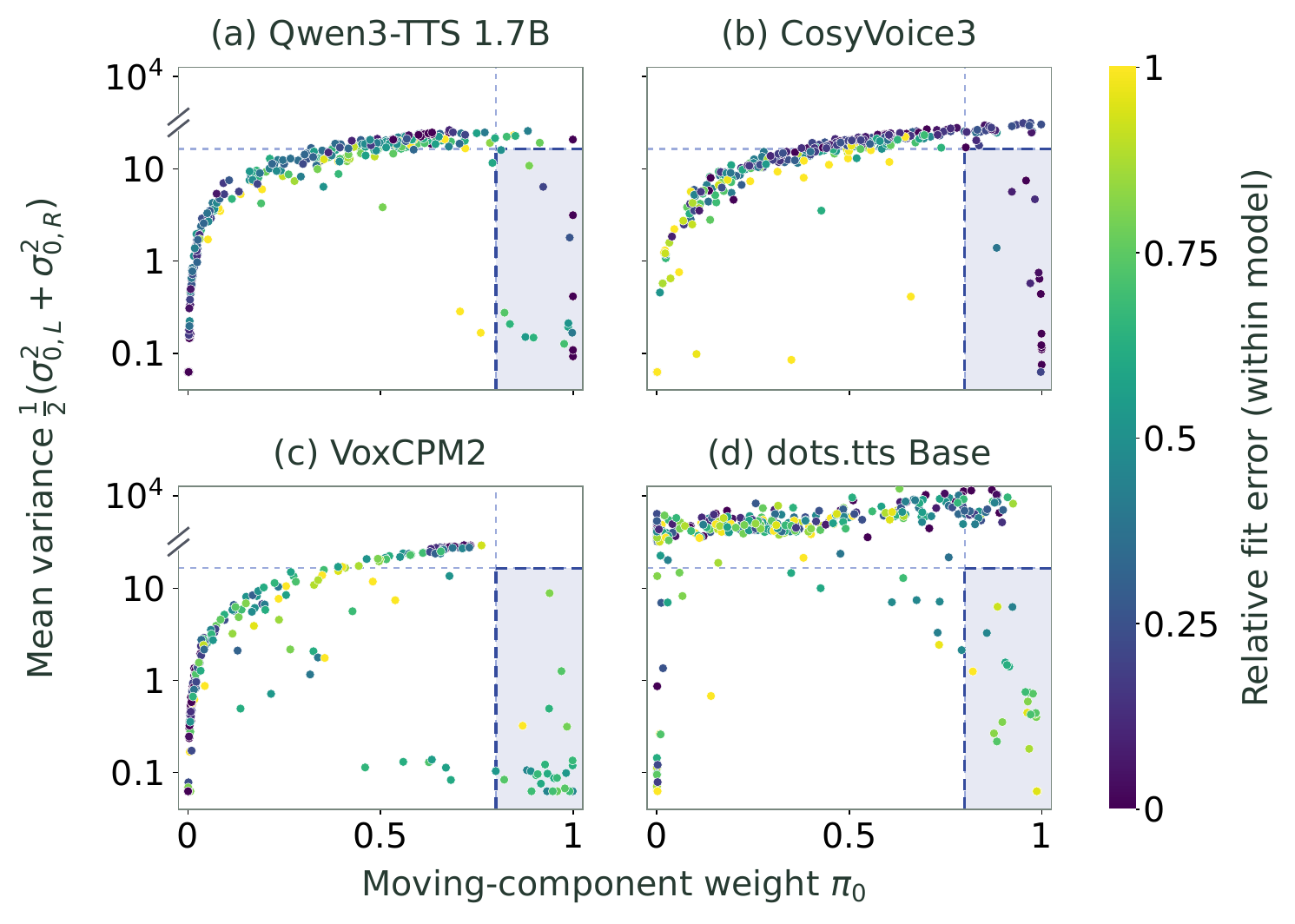}
\caption{Attention structure characterized by the fitted GMM-HMMs.
Each point represents an attention head, positioned by its moving-component weight $\pi_0$ and mean variance $\tfrac{1}{2}(\sigma_{0,L}^2+\sigma_{0,R}^2)$.
Heads toward the lower right have a more dominant and concentrated moving component, with dashed lines and blue shading marking the candidate screening region ($\pi_0 \ge 0.8$, $\tfrac{1}{2}(\sigma_{0,L}^2+\sigma_{0,R}^2) \le 16.5$).
Darker colors indicate lower validation fit error (average squared Hellinger distance, normalized within each model), corresponding to closer agreement between the fitted three-component GMM-HMM reference distributions and observed attention.
All heads are shown.}
\label{fig:fit_diagnostics}
\end{figure}

Figure~\ref{fig:fit_diagnostics} shows diverse moving-component weights and widths, with only a small subset of heads in each of the four models exhibiting a dominant, concentrated moving component, underscoring the need to model and screen heads individually.
Following the criteria in Section~\ref{sec:fit-modeling}, AFTER selects alignment heads from the lower-right region of Fig.~\ref{fig:fit_diagnostics} that also achieve low validation fit error (darker points), indicating close agreement between the fitted reference distributions and validation attention.

\subsection{Attention-Constrained Inference 2}
\label{sec:exp-aci2}

\subsubsection{Experimental Setup}
\runinbreak

\paragraph{Evaluation data}
We evaluate challenging texts using the 400-utterance Chinese Seed-TTS-Eval hard set~\cite{anastassiou2024seedtts,seedttsevalrepo}.
Following its use of tongue twisters and repetitive texts to test synthesis robustness, we construct an English set of 200 long tongue twisters and 200 texts containing repeated words and phrases, paired with English Seed-TTS-Eval prompts.
For each model configuration and inference strategy, each hard text is synthesized with three fixed seeds, giving 1,200 synthesis trials per language.
We also evaluate the ordinary English (en) and Chinese (zh) test sets of Seed-TTS-Eval, comprising 1,088 and 2,020 utterances, respectively, with one fixed seed to assess whether attention control preserves content accuracy and speaker similarity on ordinary texts.
The four evaluation shards are denoted Extended en-hard, zh-hard, en, and zh, respectively, for the constructed English hard texts, the Chinese hard set, and the two ordinary-text sets.

We construct a synthesis development set (dev-hard) of 50 English and 50 Chinese targets to select the number of attention heads and set the default soft-mask parameters for synthesis.
In each language, 25 targets are tongue twisters and 25 contain repeated words or phrases.
We use the lengths of the hard test texts in each language as a guide when writing these targets.
We draw 3--6~s prompts from the Common Voice~\cite{ardila2020commonvoice} test splits (en, version 20.0, and zh-CN, version 24.0), using a different speaker for each target within a language.
After normalization, the longest sequences shared by development and Seed-TTS-Eval texts are three consecutive words in English and four consecutive characters in Chinese.
We synthesize each development item with two random seeds distinct from those used for testing.

For long-form synthesis, we use a fixed subset of Long-TTS-Eval~\cite{wang2025mgmomni} containing 68 English texts of 300--600 whitespace-delimited words and 65 Chinese texts of 600--950 Han characters.
We evaluate Qwen3-TTS and VoxCPM2, two model families that support minutes-long generation, on this long-text subset.
Each text is also synthesized in one request with three fixed seeds, giving 204 English and 195 Chinese trials per strategy and model.

\paragraph{Metrics}
We measure content accuracy using word error rate (WER) for English and character error rate (CER) for Chinese.
To reduce sensitivity to ASR errors, we transcribe each generated utterance with two recognizers and select the transcript with the lower error against the reference.
For each synthesized utterance $n$, let $\mathrm{ref}^{(n)}$ be its normalized reference text and $E_j^{(n)}$ be the word- or character-level edit distance between $\mathrm{ref}^{(n)}$ and the normalized transcript from recognizer $j\in\{1,2\}$.
Selecting the lower-error transcript for each utterance gives
\begin{equation}
\text{Best-WER/CER}
=100\%\,\frac{\sum_n\min_jE_j^{(n)}}
{\sum_n|\mathrm{ref}^{(n)}|}.
\label{eq:best-error-rate}
\end{equation}
The sums cover all synthesized utterances across the texts and fixed seeds, and $|\mathrm{ref}^{(n)}|$ counts reference words or characters.
The recognizer set, checkpoints, and normalization are fixed across TTS systems.
Throughout the tables, WER and CER denote Best-WER and Best-CER, respectively.

For Seed-TTS-Eval, the English recognizers are Whisper-large-v3~\cite{radford2023whisper} and Parakeet-TDT-1.1B~\cite{xu2023efficient}, and the Chinese recognizers are Paraformer~\cite{gao2022paraformer} and Qwen3-ASR-1.7B~\cite{shi2026qwen3asr}.
For Long-TTS-Eval, we replace Whisper-large-v3 with Qwen3-ASR-1.7B for English to improve recognition of long segments and retain the same Chinese recognizers.
Long recordings are transcribed in nonoverlapping 60-second windows, and each recognizer's transcripts are concatenated before computing the utterance-level edit distance in Eq.~\eqref{eq:best-error-rate}.

Speaker similarity (SIM) uses the WavLM~\cite{chen2022wavlm} model fine-tuned for speaker verification from the Seed-TTS-Eval evaluation suite.
For Long-TTS-Eval, we additionally evaluate perceptual speech quality using Non-Intrusive Speech Quality Assessment (NISQA)~\cite{mittag2021nisqa}.
For Long-TTS-Eval, SIM and NISQA are computed in 10-second windows, merging a final segment shorter than one second into the preceding window.
Window scores are duration-weighted within each trial, and trials receive equal weight within each evaluation set.
Reported SIM and NISQA averages give equal weight to the English and Chinese sets.

\paragraph{Inference strategies}
We call generation without attention control or rollback recovery \textit{raw decoding}.
We compare raw decoding, ACI~\cite{wang2024aci}, LACI~\cite{wang2026laci}, and ACI 2.
For each model, all inference strategies use the same checkpoint, target texts, prompts, sampling parameters, and random seeds.
ACI applies a hard attention window, while LACI detects insufficient coverage or stalled progress and rolls back generation before temporarily applying hard attention control.
ACI 2 updates each alignment head's HMM state using its original prompt attention, so its alignment history at the start of decoding reflects the model's response to the prompt.
The soft mask is applied only during decoding.
Based on preliminary runs across models on dev-hard, we empirically set the default soft-mask parameters to \mbox{$\lambda=0.99$} and \mbox{$\tau=0.01$}.
When Qwen3-TTS receives streaming text input, the AR decoder takes the sum of text and speech embeddings as input, so we use gentler suppression (\mbox{$\lambda=0.95$}).
For ACI, LACI, and ACI 2, we follow each strategy's own head ranking (Section~\ref{sec:fit-modeling} for ACI 2 and Appendix~\ref{app:evaluation-protocol} for ACI and LACI), evaluate the highest-ranked head alone, then the first two together, and so on up to 16, and choose the head count minimizing the mean of English WER and Chinese CER on dev-hard for synthesis in both languages.
Appendix~\mbox{\ref{app:evaluation-protocol}} gives the implementation and parameter settings used to reproduce ACI and LACI.

\subsubsection{Results}
We report synthesis robustness across Seed-TTS-Eval and Long-TTS-Eval, followed by control ablations and inference efficiency.

\paragraph{Robustness on Seed-TTS-Eval}
Tables~\mbox{\ref{tab:aai_hard}} and~\mbox{\ref{tab:aai_hard_streaming}} compare inference strategies on the Extended en-hard and zh-hard shards of Seed-TTS-Eval with full-text and streaming input, respectively.
\begin{table}[!t]
\caption{Results on the Extended en-hard and zh-hard shards of Seed-TTS-Eval with full-text input.}
\label{tab:aai_hard}
\centering\footnotesize
\setlength{\tabcolsep}{1.5pt}
\begin{tabular*}{\columnwidth}{@{\extracolsep{\fill}}llccc@{}}
\toprule
Model & Strategy & \shortstack{Ext. en-hard\\WER (\%)$\downarrow$} & \shortstack{zh-hard\\CER (\%)$\downarrow$} & SIM (\%)$\uparrow$ \\
\midrule
\multirow[c]{4}{*}{Qwen3-TTS 0.6B} & Raw & \tabnum{0.00}{8.61} & \tabnum{0.00}{5.88} & \tabnum{00.0}{72.7} \\
 & ACI~\cite{wang2024aci} & \tabnum{0.00}{8.16} & \tabnum{0.00}{5.26} & \tabnum{00.0}{72.7} \\
 & LACI~\cite{wang2026laci} & \tabnum{0.00}{8.77} & \tabnum{0.00}{5.91} & \tabnum{00.0}{72.6} \\
\groupmethodband{4}
 & ACI 2 & \tabnum{0.00}{\textbf{7.55}} & \tabnum{0.00}{\textbf{5.04}} & \tabnum{00.0}{72.8} \\
\noalign{\vskip 3pt\hbox to\columnwidth{\xleaders\hbox{\rule{3pt}{0.4pt}\hskip 2pt}\hfill}\vskip 3pt}
\multirow[c]{4}{*}{Qwen3-TTS 1.7B} & Raw & \tabnum{0.00}{7.93} & \tabnum{0.00}{5.05} & \tabnum{00.0}{72.6} \\
 & ACI & \tabnum{0.00}{8.38} & \tabnum{0.00}{4.84} & \tabnum{00.0}{72.4} \\
 & LACI & \tabnum{0.00}{8.09} & \tabnum{0.00}{5.12} & \tabnum{00.0}{72.7} \\
\groupmethodband{4}
 & ACI 2 & \tabnum{0.00}{\textbf{6.87}} & \tabnum{0.00}{\textbf{4.05}} & \tabnum{00.0}{72.4} \\
\noalign{\vskip 3pt\hbox to\columnwidth{\xleaders\hbox{\rule{3pt}{0.4pt}\hskip 2pt}\hfill}\vskip 3pt}
\multirow[c]{4}{*}{CosyVoice3} & Raw & \tabnum{0.00}{9.09} & \tabnum{0.00}{4.34} & \tabnum{00.0}{73.0} \\
 & ACI & \tabnum{0.00}{8.13} & \tabnum{0.00}{3.77} & \tabnum{00.0}{73.1} \\
 & LACI & \tabnum{0.00}{8.43} & \tabnum{0.00}{4.03} & \tabnum{00.0}{73.0} \\
\groupmethodband{4}
 & ACI 2 & \tabnum{0.00}{\textbf{7.60}} & \tabnum{0.00}{\textbf{3.22}} & \tabnum{00.0}{73.1} \\
\noalign{\vskip 3pt\hbox to\columnwidth{\xleaders\hbox{\rule{3pt}{0.4pt}\hskip 2pt}\hfill}\vskip 3pt}
\multirow[c]{4}{*}{CosyVoice3 RL} & Raw & \tabnum{0.00}{8.13} & \tabnum{0.00}{3.73} & \tabnum{00.0}{72.3} \\
 & ACI & \tabnum{0.00}{7.32} & \tabnum{0.00}{4.15} & \tabnum{00.0}{72.5} \\
 & LACI & \tabnum{0.00}{7.86} & \tabnum{0.00}{3.29} & \tabnum{00.0}{72.4} \\
\groupmethodband{4}
 & ACI 2 & \tabnum{0.00}{\textbf{7.08}} & \tabnum{0.00}{\textbf{2.69}} & \tabnum{00.0}{72.5} \\
\noalign{\vskip 3pt\hbox to\columnwidth{\xleaders\hbox{\rule{3pt}{0.4pt}\hskip 2pt}\hfill}\vskip 3pt}
\multirow[c]{4}{*}{VoxCPM2} & Raw & \tabnum{0.00}{9.56} & \tabnum{0.00}{6.58} & \tabnum{00.0}{71.7} \\
 & ACI & \tabnum{0.00}{8.16} & \tabnum{0.00}{4.75} & \tabnum{00.0}{71.7} \\
 & LACI & \tabnum{0.00}{8.53} & \tabnum{0.00}{6.43} & \tabnum{00.0}{71.7} \\
\groupmethodband{4}
 & ACI 2 & \tabnum{0.00}{\textbf{7.10}} & \tabnum{0.00}{\textbf{3.60}} & \tabnum{00.0}{71.9} \\
\noalign{\vskip 3pt\hbox to\columnwidth{\xleaders\hbox{\rule{3pt}{0.4pt}\hskip 2pt}\hfill}\vskip 3pt}
\multirow[c]{4}{*}{dots.tts Base} & Raw & \tabnum{0.00}{8.48} & \tabnum{0.00}{5.92} & \tabnum{00.0}{77.7} \\
 & ACI & \tabnum{0.00}{8.47} & \tabnum{0.00}{4.63} & \tabnum{00.0}{77.7} \\
 & LACI & \tabnum{0.00}{8.61} & \tabnum{0.00}{5.88} & \tabnum{00.0}{77.8} \\
\groupmethodband{4}
 & ACI 2 & \tabnum{0.00}{\textbf{7.56}} & \tabnum{0.00}{\textbf{4.03}} & \tabnum{00.0}{77.8} \\
\noalign{\vskip 3pt\hbox to\columnwidth{\xleaders\hbox{\rule{3pt}{0.4pt}\hskip 2pt}\hfill}\vskip 3pt}
\multirow[c]{4}{*}{dots.tts SOAR} & Raw & \tabnum{0.00}{8.29} & \tabnum{0.00}{6.01} & \tabnum{00.0}{78.2} \\
 & ACI & \tabnum{0.00}{8.36} & \tabnum{0.00}{5.01} & \tabnum{00.0}{78.1} \\
 & LACI & \tabnum{0.00}{8.56} & \tabnum{0.00}{5.62} & \tabnum{00.0}{78.2} \\
\groupmethodband{4}
 & ACI 2 & \tabnum{0.00}{\textbf{7.69}} & \tabnum{0.00}{\textbf{4.07}} & \tabnum{00.0}{78.1} \\
\bottomrule
\end{tabular*}
\end{table}
\begin{table}[!t]
\caption{Results on the Extended en-hard and zh-hard shards of Seed-TTS-Eval with streaming input.}
\label{tab:aai_hard_streaming}
\centering\footnotesize
\setlength{\tabcolsep}{1.5pt}
\begin{tabular*}{\columnwidth}{@{\extracolsep{\fill}}llccc@{}}
\toprule
Model & Strategy & \shortstack{Ext. en-hard\\WER (\%)$\downarrow$} & \shortstack{zh-hard\\CER (\%)$\downarrow$} & SIM (\%)$\uparrow$ \\
\midrule
\multirow[c]{4}{*}{Qwen3-TTS 0.6B} & Raw & \tabnum{0.00}{8.69} & \tabnum{0.00}{5.70} & \tabnum{00.0}{72.5} \\
 & ACI~\cite{wang2024aci} & \tabnum{0.00}{8.55} & \tabnum{0.00}{5.35} & \tabnum{00.0}{72.6} \\
 & LACI~\cite{wang2026laci} & \tabnum{0.00}{8.98} & \tabnum{0.00}{5.65} & \tabnum{00.0}{72.7} \\
\groupmethodband{4}
 & ACI 2 & \tabnum{0.00}{\textbf{8.12}} & \tabnum{0.00}{\textbf{5.05}} & \tabnum{00.0}{72.5} \\
\noalign{\vskip 3pt\hbox to\columnwidth{\xleaders\hbox{\rule{3pt}{0.4pt}\hskip 2pt}\hfill}\vskip 3pt}
\multirow[c]{4}{*}{Qwen3-TTS 1.7B} & Raw & \tabnum{0.00}{8.04} & \tabnum{0.00}{5.16} & \tabnum{00.0}{72.9} \\
 & ACI & \tabnum{0.00}{7.73} & \tabnum{0.00}{4.57} & \tabnum{00.0}{72.7} \\
 & LACI & \tabnum{0.00}{7.61} & \tabnum{0.00}{4.67} & \tabnum{00.0}{73.0} \\
\groupmethodband{4}
 & ACI 2 & \tabnum{0.00}{\textbf{7.04}} & \tabnum{0.00}{\textbf{4.07}} & \tabnum{00.0}{73.0} \\
\noalign{\vskip 3pt\hbox to\columnwidth{\xleaders\hbox{\rule{3pt}{0.4pt}\hskip 2pt}\hfill}\vskip 3pt}
\multirow[c]{4}{*}{CosyVoice3} & Raw & \tabnum{0.00}{8.49} & \tabnum{0.00}{5.66} & \tabnum{00.0}{72.9} \\
 & ACI & \tabnum{0.00}{8.15} & \tabnum{0.00}{5.02} & \tabnum{00.0}{72.8} \\
 & LACI & \tabnum{0.00}{8.46} & \tabnum{0.00}{5.52} & \tabnum{00.0}{72.9} \\
\groupmethodband{4}
 & ACI 2 & \tabnum{0.00}{\textbf{7.69}} & \tabnum{0.00}{\textbf{4.23}} & \tabnum{00.0}{73.0} \\
\noalign{\vskip 3pt\hbox to\columnwidth{\xleaders\hbox{\rule{3pt}{0.4pt}\hskip 2pt}\hfill}\vskip 3pt}
\multirow[c]{4}{*}{CosyVoice3 RL} & Raw & \tabnum{0.00}{8.50} & \tabnum{0.00}{4.82} & \tabnum{00.0}{72.3} \\
 & ACI & \tabnum{0.00}{8.27} & \tabnum{0.00}{4.91} & \tabnum{00.0}{72.3} \\
 & LACI & \tabnum{0.00}{8.41} & \tabnum{0.00}{4.74} & \tabnum{00.0}{72.2} \\
\groupmethodband{4}
 & ACI 2 & \tabnum{0.00}{\textbf{7.45}} & \tabnum{0.00}{\textbf{3.04}} & \tabnum{00.0}{72.2} \\
\bottomrule
\end{tabular*}
\end{table}
\begin{table}[!t]
\caption{Mean performance on the ordinary en and zh shards of Seed-TTS-Eval.}
\label{tab:seed_ordinary}
\centering\footnotesize
\setlength{\tabcolsep}{1.5pt}
\begin{tabular*}{\columnwidth}{@{\extracolsep{\fill}}llccc@{}}
\toprule
Input & Strategy & en WER (\%)$\downarrow$ & zh CER (\%)$\downarrow$ & SIM (\%)$\uparrow$ \\
\midrule
\multirow[c]{4}{*}{Full-text} & Raw & \tabnum{0.00}{0.94} & \tabnum{0.00}{\textbf{0.48}} & \tabnum{00.0}{75.3} \\
 & ACI~\cite{wang2024aci} & \tabnum{0.00}{0.97} & \tabnum{0.00}{\textbf{0.48}} & \tabnum{00.0}{75.3} \\
 & LACI~\cite{wang2026laci} & \tabnum{0.00}{\textbf{0.90}} & \tabnum{0.00}{0.49} & \tabnum{00.0}{75.3} \\
\groupmethodband{4}
 & ACI 2 & \tabnum{0.00}{0.93} & \tabnum{0.00}{0.49} & \tabnum{00.0}{75.3} \\
\noalign{\vskip 3pt\hbox to\columnwidth{\xleaders\hbox{\rule{3pt}{0.4pt}\hskip 2pt}\hfill}\vskip 3pt}
\multirow[c]{4}{*}{Streaming} & Raw & \tabnum{0.00}{0.93} & \tabnum{0.00}{0.51} & \tabnum{00.0}{73.7} \\
 & ACI & \tabnum{0.00}{0.97} & \tabnum{0.00}{0.93} & \tabnum{00.0}{73.6} \\
 & LACI & \tabnum{0.00}{0.90} & \tabnum{0.00}{0.52} & \tabnum{00.0}{73.7} \\
\groupmethodband{4}
 & ACI 2 & \tabnum{0.00}{\textbf{0.84}} & \tabnum{0.00}{\textbf{0.47}} & \tabnum{00.0}{73.8} \\
\bottomrule
\end{tabular*}
\end{table}
\looseness=-1 Across model families and input modes, ACI 2 consistently reduces recognition errors on Extended en-hard and zh-hard relative to raw decoding, ACI, and LACI.
The gains are largest for VoxCPM2, whose English WER falls from 9.56\% to 7.10\% and Chinese CER from 6.58\% to 3.60\%.
Improvements also persist for checkpoints post-trained for synthesis robustness, such as CosyVoice3 RL and dots.tts SOAR, showing that inference-time alignment control remains useful after prior robustness optimization.
Notably, on CosyVoice3 with full-text input, applying ACI 2 to the base model outperforms raw decoding of the RL-optimized checkpoint in both content accuracy and speaker similarity (7.60\% vs.\ 8.13\% WER, 3.22\% vs.\ 3.73\% CER, and 73.1\% vs.\ 72.3\% SIM), while also further improving the RL checkpoint itself.

Table~\mbox{\ref{tab:seed_ordinary}} shows that ACI 2 maintains recognition accuracy and speaker similarity comparable to raw decoding on the en and zh shards of Seed-TTS-Eval.
In both input modes, SIM differs from raw decoding by at most 0.1 percentage points.
Within each input mode, we weight checkpoints equally: seven for full-text input and four for streaming input.

\paragraph{Long-form robustness}
Table~\mbox{\ref{tab:long_main}} tests whether the same control approach extends to longer single-request synthesis.
\begin{table}[!t]
\caption{Synthesis on the selected Long-TTS-Eval subset.}
\label{tab:long_main}
\centering\footnotesize
\setlength{\tabcolsep}{1.5pt}
\begin{tabular*}{\columnwidth}{@{\extracolsep{\fill}}llcccc@{}}
\toprule
\shortstack[l]{Model \&\\input} & \raisebox{0.5\normalbaselineskip}{Strategy} & \shortstack{en WER\\(\%)$\downarrow$} & \shortstack{zh CER\\(\%)$\downarrow$} & \shortstack{SIM\\(\%)$\uparrow$} & \raisebox{0.5\normalbaselineskip}{NISQA$\uparrow$} \\
\midrule
\multirow[c]{5}{*}{\shortstack[l]{Qwen3-TTS\\0.6B\\Full-text}} & Raw & \tabnum{00.00}{10.63} & \tabnum{00.00}{15.56} & \tabnum{00.0}{60.7} & \tabnum{0.00}{3.67} \\
 & ACI~\cite{wang2024aci} & \tabnum{00.00}{9.67} & \tabnum{00.00}{15.54} & \tabnum{00.0}{60.9} & \tabnum{0.00}{3.68} \\
 & LACI~\cite{wang2026laci} & \tabnum{00.00}{12.81} & \tabnum{00.00}{16.57} & \tabnum{00.0}{59.5} & \tabnum{0.00}{3.64} \\
\groupmethodband{5}
 & ACI 2 & \tabnum{00.00}{\textbf{5.82}} & \tabnum{00.00}{\textbf{14.93}} & \tabnum{00.0}{61.6} & \tabnum{0.00}{3.66} \\
\groupmethodband{5}
 & ACI 2 + LACI & \tabnum{00.00}{6.55} & \tabnum{00.00}{14.95} & \tabnum{00.0}{62.2} & \tabnum{0.00}{3.68} \\
\noalign{\vskip 3pt\hbox to\columnwidth{\xleaders\hbox{\rule{3pt}{0.4pt}\hskip 2pt}\hfill}\vskip 3pt}
\multirow[c]{5}{*}{\shortstack[l]{Qwen3-TTS\\0.6B\\Streaming}} & Raw & \tabnum{00.00}{9.25} & \tabnum{00.00}{19.93} & \tabnum{00.0}{59.6} & \tabnum{0.00}{3.59} \\
 & ACI & \tabnum{00.00}{7.44} & \tabnum{00.00}{\textbf{13.85}} & \tabnum{00.0}{62.1} & \tabnum{0.00}{3.65} \\
 & LACI & \tabnum{00.00}{9.10} & \tabnum{00.00}{20.66} & \tabnum{00.0}{59.4} & \tabnum{0.00}{3.58} \\
\groupmethodband{5}
 & ACI 2 & \tabnum{00.00}{5.81} & \tabnum{00.00}{14.42} & \tabnum{00.0}{61.8} & \tabnum{0.00}{3.65} \\
\groupmethodband{5}
 & ACI 2 + LACI & \tabnum{00.00}{\textbf{5.52}} & \tabnum{00.00}{14.08} & \tabnum{00.0}{63.0} & \tabnum{0.00}{3.69} \\
\noalign{\vskip 3pt\hbox to\columnwidth{\xleaders\hbox{\rule{3pt}{0.4pt}\hskip 2pt}\hfill}\vskip 3pt}
\multirow[c]{5}{*}{\shortstack[l]{Qwen3-TTS\\1.7B\\Full-text}} & Raw & \tabnum{00.00}{6.61} & \tabnum{00.00}{10.57} & \tabnum{00.0}{62.3} & \tabnum{0.00}{3.91} \\
 & ACI & \tabnum{00.00}{7.57} & \tabnum{00.00}{10.18} & \tabnum{00.0}{61.3} & \tabnum{0.00}{3.88} \\
 & LACI & \tabnum{00.00}{6.87} & \tabnum{00.00}{10.95} & \tabnum{00.0}{61.6} & \tabnum{0.00}{3.88} \\
\groupmethodband{5}
 & ACI 2 & \tabnum{00.00}{6.10} & \tabnum{00.00}{10.08} & \tabnum{00.0}{61.9} & \tabnum{0.00}{3.90} \\
\groupmethodband{5}
 & ACI 2 + LACI & \tabnum{00.00}{\textbf{5.36}} & \tabnum{00.00}{\textbf{8.70}} & \tabnum{00.0}{62.6} & \tabnum{0.00}{3.93} \\
\noalign{\vskip 3pt\hbox to\columnwidth{\xleaders\hbox{\rule{3pt}{0.4pt}\hskip 2pt}\hfill}\vskip 3pt}
\multirow[c]{5}{*}{\shortstack[l]{Qwen3-TTS\\1.7B\\Streaming}} & Raw & \tabnum{00.00}{8.48} & \tabnum{00.00}{16.88} & \tabnum{00.0}{56.9} & \tabnum{0.00}{3.77} \\
 & ACI & \tabnum{00.00}{6.76} & \tabnum{00.00}{13.82} & \tabnum{00.0}{58.4} & \tabnum{0.00}{3.70} \\
 & LACI & \tabnum{00.00}{8.63} & \tabnum{00.00}{15.09} & \tabnum{00.0}{58.6} & \tabnum{0.00}{3.82} \\
\groupmethodband{5}
 & ACI 2 & \tabnum{00.00}{6.31} & \tabnum{00.00}{14.17} & \tabnum{00.0}{57.9} & \tabnum{0.00}{3.81} \\
\groupmethodband{5}
 & ACI 2 + LACI & \tabnum{00.00}{\textbf{5.74}} & \tabnum{00.00}{\textbf{12.65}} & \tabnum{00.0}{59.2} & \tabnum{0.00}{3.85} \\
\noalign{\vskip 3pt\hbox to\columnwidth{\xleaders\hbox{\rule{3pt}{0.4pt}\hskip 2pt}\hfill}\vskip 3pt}
\multirow[c]{5}{*}{\shortstack[l]{VoxCPM2\\Full-text}} & Raw & \tabnum{00.00}{16.88} & \tabnum{00.00}{11.47} & \tabnum{00.0}{62.6} & \tabnum{0.00}{4.30} \\
 & ACI & \tabnum{00.00}{17.66} & \tabnum{00.00}{10.90} & \tabnum{00.0}{59.7} & \tabnum{0.00}{4.21} \\
 & LACI & \tabnum{00.00}{13.62} & \tabnum{00.00}{10.00} & \tabnum{00.0}{61.3} & \tabnum{0.00}{4.28} \\
\groupmethodband{5}
 & ACI 2 & \tabnum{00.00}{\textbf{9.64}} & \tabnum{00.00}{8.44} & \tabnum{00.0}{61.4} & \tabnum{0.00}{4.27} \\
\groupmethodband{5}
 & ACI 2 + LACI & \tabnum{00.00}{9.75} & \tabnum{00.00}{\textbf{8.31}} & \tabnum{00.0}{61.5} & \tabnum{0.00}{4.27} \\
\bottomrule
\end{tabular*}
\end{table}
Relative to raw decoding, ACI 2 reduces both English and Chinese recognition error across all five evaluated model configurations, lowering mean English WER by 35.0\% and mean Chinese CER by 16.6\%.
Whereas hard-window ACI and LACI are sensitive to head selection and often degrade relative to raw decoding when head sets chosen on dev-hard are transferred to long-form synthesis, ACI 2 applies soft masks derived from each head's fitted attention distribution and transfers reliably to minutes-long utterances.
Across the evaluated model configurations, average SIM and NISQA remain comparable to raw decoding.

LACI detects failures, rolls back generation, and applies temporary attention constraints based on ACI.
Our improvement to the attention constraint is orthogonal to this detection and rollback mechanism.
We combine them by replacing LACI's ACI-based hard constraints with ACI 2's soft constraints, which remain active during both normal decoding and recovery.
Combining ACI 2 with LACI consistently outperforms LACI alone across all five model configurations and generally reduces recognition error relative to ACI 2 alone (Table~\mbox{\ref{tab:long_main}}).
For example, on Qwen3-TTS 1.7B with full-text input, the combination reduces WER and CER by 0.74 and 1.38 percentage points, respectively, relative to ACI 2 alone.

\paragraph{Control ablations}
\label{sec:control-ablations}
ACI 2 aims to guide alignment while preserving each head's learned attention structure.
We examine three design choices on Qwen3-TTS 1.7B and dots.tts Base by removing the stationary components from the reference distribution, replacing the soft mask with a hard mask, and changing the KL direction in both fitting and inference (Table~\mbox{\ref{tab:control-ablations}}).
We also test whether ACI 2's gains persist when all three inference strategies use the same attention heads across all evaluated checkpoints (Table~\mbox{\ref{tab:shared_heads}}).

\begin{table}[!t]
\caption{Ablations on the Extended en-hard and zh-hard shards of Seed-TTS-Eval with full-text input.}
\label{tab:control-ablations}
\centering\footnotesize
\setlength{\tabcolsep}{0.5pt}
\renewcommand{\arraystretch}{1.12}
\begin{tabular*}{\columnwidth}{@{\extracolsep{\fill}}lccccc@{}}
\toprule
\multirow[c]{2}{*}{Variant} & \multicolumn{2}{c}{Qwen3-TTS 1.7B} & \multicolumn{2}{c}{dots.tts Base} & Avg. \\
\cmidrule(lr){2-3}\cmidrule(lr){4-5}
 & WER (\%)$\downarrow$ & CER (\%)$\downarrow$ & WER (\%)$\downarrow$ & CER (\%)$\downarrow$ & SIM (\%)$\uparrow$ \\
\midrule
Raw & \tabnum{0.00}{7.93} & \tabnum{0.00}{5.05} & \tabnum{0.00}{8.48} & \tabnum{00.00}{5.92} & \tabnum{00.0}{75.2} \\
\methodband{6}
ACI 2 & \tabnum{0.00}{6.87} & \tabnum{0.00}{4.05} & \tabnum{0.00}{\textbf{7.56}} & \tabnum{00.00}{\textbf{4.03}} & \tabnum{00.0}{75.1} \\
Hard mask & \tabnum{0.00}{7.33} & \tabnum{0.00}{\textbf{3.91}} & \tabnum{0.00}{7.78} & \tabnum{00.00}{4.34} & \tabnum{00.0}{75.1} \\
\addlinespace[2pt]
\multicolumn{6}{l}{Moving component only} \\
\hspace{3pt}Fixed heads & \tabnum{0.00}{\textbf{6.76}} & \tabnum{0.00}{3.95} & \tabnum{0.00}{7.80} & \tabnum{00.00}{4.13} & \tabnum{00.0}{75.2} \\
\hspace{3pt}Reselected heads & \tabnum{0.00}{\textbf{6.76}} & \tabnum{0.00}{3.95} & \tabnum{0.00}{9.21} & \tabnum{00.00}{10.28} & \tabnum{00.0}{75.2} \\
\addlinespace[2pt]
Forward KL & \tabnum{0.00}{7.67} & \tabnum{0.00}{4.56} & \tabnum{0.00}{8.39} & \tabnum{00.00}{5.67} & \tabnum{00.0}{75.2} \\
\bottomrule
\end{tabular*}
\end{table}

\noindent\textit{Modeling attention sinks.}
To examine the role of stationary attention sinks, we retain only the moving component and refit the HMM.
We first keep the heads selected using the three-component GMM-HMM, then repeat head selection using the new fit while keeping the number of heads unchanged.
For Qwen3-TTS, the selected heads have a median moving-component weight $\pi_0$ of approximately \mbox{$1-7\times10^{-6}$} and a minimum of \mbox{$1-1.4\times10^{-5}$}, so the reference distribution already approximates a single moving component.
Reselecting heads returns the same four heads, and both variants achieve recognition accuracy close to that of ACI 2 with all three components.
For dots.tts, removing stationary components increases error in both languages even with the same heads, and reselecting heads leads to a much larger degradation.
In the complete fit, the selected heads have a median $\pi_0$ of 0.941 and a minimum of 0.857, leaving appreciable mass in attention sinks.
This contrast supports the value of three-component attention modeling for both head selection and control when attention alignment extends beyond a clean diagonal to include attention sinks.

\noindent\textit{Soft versus hard masking.}
The hard mask retains only positions on the unit plateau of the soft mask in Eq.~\mbox{\eqref{eq:aci2-soft-mask}}, setting all other weights to zero.
For Qwen3-TTS, the hard mask increases English WER while slightly reducing Chinese CER.
For dots.tts, it increases error in both languages.
The result supports graded suppression, which leaves room for attention structure that the fitted GMM does not fully capture.

\noindent\textit{Matching observed attention.}
We replace reverse KL with forward KL in both HMM fitting and online alignment inference (Appendix~\ref{app:fit-forward}).
Error increases in both languages for Qwen3-TTS and dots.tts.
Forward KL encourages the reference distribution to cover observed attention mass, whereas reverse KL penalizes reference mass at positions receiving little attention.
The lower error under reverse KL is consistent with this mode-seeking behavior in both HMM fitting and online alignment tracking, favoring reference distributions and states supported by the observed attention.

\noindent\textit{Using the same attention heads.}
Because ACI, LACI, and ACI 2 can select different heads, we test whether ACI 2 retains its advantage when all three strategies share the same head set.
For each checkpoint and input mode, we apply the heads selected by ACI 2 to all three strategies (Table~\ref{tab:shared_heads}).
ACI 2 achieves the lowest mean English WER and Chinese CER for both full-text input (seven checkpoints) and streaming input (four checkpoints), confirming that its gains persist on a shared head set beyond differences in head selection.

\begin{table}[!t]
\caption{Mean results on the Extended en-hard and zh-hard shards of Seed-TTS-Eval using the same attention heads for ACI, LACI, and ACI 2.}
\label{tab:shared_heads}
\centering\footnotesize
\setlength{\tabcolsep}{1.25pt}
\begin{tabular*}{\columnwidth}{@{\extracolsep{\fill}}lcccccc@{}}
\toprule
& \multicolumn{3}{c}{Full-text} & \multicolumn{3}{c}{Streaming} \\
\cmidrule(lr){2-4}\cmidrule(l){5-7}
Strategy & WER (\%)$\downarrow$ & CER (\%)$\downarrow$ & SIM (\%)$\uparrow$ & WER (\%)$\downarrow$ & CER (\%)$\downarrow$ & SIM (\%)$\uparrow$ \\
\midrule
Raw & \tabnum{0.00}{8.59} & \tabnum{0.00}{5.36} & \tabnum{00.0}{74.0} & \tabnum{00.00}{8.43} & \tabnum{0.00}{5.34} & \tabnum{00.0}{72.7} \\
ACI & \tabnum{0.00}{8.15} & \tabnum{0.00}{4.60} & \tabnum{00.0}{74.0} & \tabnum{00.00}{11.28} & \tabnum{0.00}{5.66} & \tabnum{00.0}{72.3} \\
LACI & \tabnum{0.00}{8.37} & \tabnum{0.00}{4.94} & \tabnum{00.0}{74.0} & \tabnum{00.00}{8.36} & \tabnum{0.00}{5.15} & \tabnum{00.0}{72.6} \\
\methodband{7}
ACI 2 & \tabnum{0.00}{\textbf{7.35}} & \tabnum{0.00}{\textbf{3.82}} & \tabnum{00.0}{74.1} & \tabnum{00.00}{\textbf{7.58}} & \tabnum{0.00}{\textbf{4.10}} & \tabnum{00.0}{72.7} \\
\bottomrule
\end{tabular*}
\end{table}

\paragraph{Efficient inference}
We measure the computational cost of continuous alignment feedback on long-horizon 5- and 10-minute full-text AR TTS generation, where the growing speech key--value cache amplifies any unfused per-step overhead, through backbone execution time, complete synthesis time, and first-audio latency.
We report the accumulated execution time of the backbone large language model (LLM) as LLM time.
Synthesis time and first-audio latency are measured from request start until the complete waveform and the first playable audio chunk emitted by each model's streaming vocoder (320~ms for Qwen3-TTS and 80~ms for dots.tts) are available on the host, respectively.
We benchmark Qwen3-TTS 1.7B and dots.tts Base at batch size 1 in bfloat16 precision after warm-up under identical compilation, execution-graph optimization, input text, and stepwise speech feedback, reporting median ACI 2 timings and percentage overhead over raw decoding.
Table~\ref{tab:aci2_efficiency} shows that ACI 2 adds less than 1\% overhead across both models, both durations, and all three metrics (with upper 95\% confidence bounds also below 1\%), ranging from $-0.37\%$ to $+0.74\%$, while remaining bit-exact with the unfused reference implementation across hidden states, controller states, key--value caches, and output waveforms.

\begin{table}[!t]
\caption{Inference latency of ACI 2 and relative overhead over paired raw decoding.}
\label{tab:aci2_efficiency}
\centering\footnotesize
\setlength{\tabcolsep}{3pt}
\begin{tabular*}{\columnwidth}{@{\extracolsep{\fill}}lccc@{}}
\toprule
Duration & LLM time (s)$\downarrow$ & Synthesis time (s)$\downarrow$ & First audio (ms)$\downarrow$ \\
\midrule
\multicolumn{4}{l}{\textit{Qwen3-TTS 1.7B}} \\
5~min & \tabnum{00.00 (+0.00\%)}{10.32 ($-0.37\%$)} & \tabnum{000.00 (+0.00\%)}{32.90 ($-0.12\%$)} & \tabnum{000.00 (+0.00\%)}{61.16 ($+0.05\%$)} \\
10~min & \tabnum{00.00 (+0.00\%)}{21.83 ($+0.12\%$)} & \tabnum{000.00 (+0.00\%)}{66.95 ($+0.04\%$)} & \tabnum{000.00 (+0.00\%)}{81.20 ($+0.42\%$)} \\
\noalign{\vskip 3pt\hbox to\columnwidth{\xleaders\hbox{\rule{3pt}{0.4pt}\hskip 2pt}\hfill}\vskip 3pt}
\multicolumn{4}{l}{\textit{dots.tts Base}} \\
5~min & \tabnum{00.00 (+0.00\%)}{4.87 ($+0.74\%$)} & \tabnum{000.00 (+0.00\%)}{79.07 ($-0.01\%$)} & \tabnum{000.00 (+0.00\%)}{130.11 ($-0.18\%$)} \\
10~min & \tabnum{00.00 (+0.00\%)}{10.32 ($+0.41\%$)} & \tabnum{000.00 (+0.00\%)}{267.52 ($+0.39\%$)} & \tabnum{000.00 (+0.00\%)}{144.96 ($+0.36\%$)} \\
\bottomrule
\end{tabular*}
\end{table}

\subsection{Alignment Calibration}
\label{sec:exp-calibration}

The alignment signals used for generation control also offer a potential source of physical text--speech alignment.

\subsubsection{Experimental Setup}
\label{sec:calibration-setup}
\runinbreak

\paragraph{Data and inputs}
We evaluate alignment calibration on Qwen3-TTS 1.7B, CosyVoice3, VoxCPM2, and dots.tts Base.
We train on speaker-disjoint recorded and model-generated speech (31,767 recorded and 1,280 generated utterances) and evaluate on both 1,672 Seed-TTS-Eval recordings (809 Chinese from DiDiSpeech-2~\cite{guo2021didispeech} and 863 English from Common Voice) and 1,672 free-generated utterances synthesized by each TTS model on the same texts.
For each utterance, we extract head outputs and intrinsic alignment states from the top four alignment heads selected using the same head ranking as in Section~\ref{sec:fit-modeling}.
MFA~\cite{mcauliffe2017mfa} boundaries provide supervision for calibrator training and serve as reference timestamps for evaluation.

\paragraph{Architecture and training}
Head outputs are encoded to 64 dimensions and concatenated with the state-mapped coordinates $\kappa_s^{[h]}$.
Online and offline calibrators use two-layer unidirectional and bidirectional LSTMs, respectively, sized to a matched budget of under 1M parameters (232 hidden units for the online LSTM and 137 per direction for the offline LSTM).
Each calibrator is trained for 100 epochs while the TTS model and fitted HMMs remain frozen.
Offline and online variants share the training data, feature construction, alignment calibration loss, and boundary decoding (Appendix~\ref{app:calibration}).

\paragraph{Baselines and metric}
We refer to our HMM-guided residual calibrators as relative calibrators (\textit{Rel.}), and compare them against the uncalibrated zero-lookahead four-head Viterbi mean $\bar{\kappa}_s$, a zero-lookahead absolute baseline (\textit{Abs.}, using the same online LSTM architecture to predict coordinates from head outputs alone without inferring alignment states), and two dedicated offline aligners: Massively Multilingual Speech connectionist temporal classification (MMS CTC)~\cite{pratap2024mms} and Qwen3-ForcedAligner (Qwen3-FA)~\cite{shi2026qwen3asr}.
For evaluation, we report boundary mean absolute error (boundary MAE, in milliseconds), defined as the mean absolute time difference between predicted and MFA reference start and end timestamps across all English words and Chinese characters, averaged equally over recorded and generated speech.

\subsubsection{Results}
We first evaluate offline calibration to examine how closely internal alignment signals correspond to physical timestamps, then evaluate synthesis progress tracking from a growing speech prefix.

\begin{figure}[!t]
\centering
\includegraphics[width=\columnwidth]{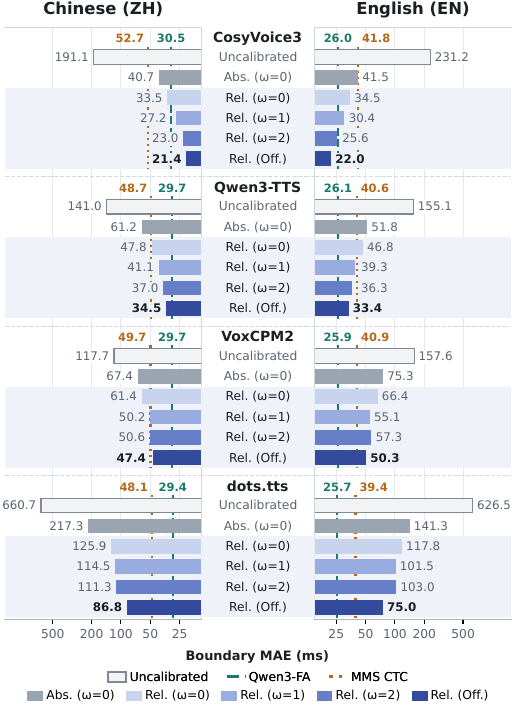}
\caption{Alignment boundary MAE (in ms, logarithmic scale) against MFA reference boundaries, averaged equally over recorded and model-generated speech across CosyVoice3, Qwen3-TTS 1.7B, VoxCPM2, and dots.tts Base.
\textit{Rel.}, \textit{Abs.}, and \textit{Uncalibrated} denote our relative Viterbi calibrators, the zero-lookahead absolute baseline, and the zero-lookahead four-head Viterbi mean $\bar{\kappa}_s$, respectively, with online lookahead $\omega\in\{0,1,2\}$ speech steps or offline decoding (\textit{Off.}).
Per-model vertical lines show Qwen3-FA and MMS CTC evaluated on the corresponding audio.}
\label{fig:alignment_main}
\end{figure}

\paragraph{Offline correspondence with physical alignment}
Offline calibration uses complete utterances to test how much physical alignment information can be recovered from each TTS model's internal signals.
Figure~\ref{fig:alignment_main} compares our Viterbi-based calibrators against the uncalibrated and absolute baselines as well as the two dedicated offline aligners on recorded and model-generated speech.
The uncalibrated four-head Viterbi mean $\bar{\kappa}_s$ already provides coarse progress tracking on CosyVoice3, Qwen3-TTS, and VoxCPM2 (117.7--231.2~ms boundary MAE).
Adding the lightweight offline calibrator reduces boundary error by 2.5--10.5$\times$ across all four families.
With under 1M parameters, CosyVoice3 offline calibration (21.4~ms Chinese, 22.0~ms English) achieves lower error against MFA references than both MMS CTC and Qwen3-FA in both languages, while Qwen3-TTS reaches 34.5~ms Chinese and 33.4~ms English, lower than MMS CTC in both languages.
Although VoxCPM2 and dots.tts yield coarser calibrated boundaries due to their lower speech frame rate (6.25~Hz), they remain accurate enough for built-in progress tracking in dialogue applications.
These results establish a measurable correspondence between the models' internal representations and physical text--speech alignment, enabling the TTS model to provide forced alignment through a lightweight calibration network.

\paragraph[Online synthesis progress tracking]{Online synthesis progress tracking}
To make this alignment information available during synthesis, we evaluate the unidirectional calibrator with $\omega\in\{0,1,2\}$ speech steps of lookahead (corresponding to 40~ms per step for CosyVoice3, 80~ms for Qwen3-TTS, and 160~ms for VoxCPM2 and dots.tts in Fig.~\ref{fig:alignment_main}).
At zero lookahead ($\omega=0$), our relative calibrator (\textit{Rel.}) consistently outperforms the absolute baseline (\textit{Abs.}) across all four models and both languages, reducing per-model bilingual-average boundary error by 10.4--32.1\%.
Adding a short speech context yields further gains: two-step lookahead ($\omega=2$) reduces per-model bilingual-average boundary error relative to zero lookahead by 12.0--28.7\%.
Across all four model families, online calibration with at most two speech steps of lookahead largely recovers the alignment accuracy obtained with access to the complete utterance.
Calibrating the model's inferred alignment states with a lightweight network thus supports both offline forced alignment and accurate online progress tracking with limited lookahead.

\section{Conclusion}

This paper introduces AFTER, a unified framework that uses intrinsic alignment feedback for robust and alignment-aware AR TTS while keeping the pretrained model frozen.
AFTER models intrinsic attention alignment with per-head GMM-HMMs, uses the inferred alignment states in ACI 2 to form soft attention masks that guide decoding, and calibrates these states with head outputs to recover physical text--speech alignment.
Integrating online alignment control into a tiled attention kernel avoids materializing the full attention matrix while keeping inference overhead below 1\%.
Experiments across four AR TTS model families show improved robustness on hard and long texts with comparable speaker similarity and predicted speech quality.
Alignment calibration recovers physical text--speech alignment across all four families, supporting both offline forced alignment and online synthesis progress tracking with limited lookahead.
Together, these capabilities point toward full-duplex dialogue systems that deliver complex replies reliably with real-time awareness of spoken progress.

%
%
\bibliographystyle{IEEEtran}
\bibliography{references_rendered}

\clearpage
\appendices
\setlength{\textfloatsep}{6pt plus 1.5pt minus 1.5pt}
\expandafter\def\expandafter\normalsize\expandafter{\normalsize\setlength{\abovedisplayskip}{1.25ex plus 2pt minus 1pt}\setlength{\belowdisplayskip}{1.25ex plus 2pt minus 1pt}}
\normalsize
\begin{table*}[!t]
\centering
\caption{Summary of notation.}
\label{tab:notation}
\footnotesize
\renewcommand{\arraystretch}{1.34}
\setlength{\tabcolsep}{4.5pt}
\begin{tabular}{@{}>{\raggedright\arraybackslash}m{0.147\linewidth}>{\raggedright\arraybackslash}m{0.526\linewidth}>{\raggedright\arraybackslash}m{0.117\linewidth}>{\raggedright\arraybackslash}m{0.157\linewidth}@{}}
\hline
\rowcolor{black!10}
Symbol & Meaning & \mbox{Superscripts} & Definition \\
\hline
\noalign{\vskip 5pt}
\rowcolor{black!10}
\multicolumn{4}{@{}l@{}}{\textbf{Sequences and attention}}\\*
\rowcolor{black!5}
$\boldsymbol x,\allowbreak \boldsymbol y$; $T,\allowbreak S$ & Text sequence $\boldsymbol x$ of length $T$ and speech sequence $\boldsymbol y$ of length $S$, indexed by $t$ and $s$, respectively. & $(n)$ & Sec.~\ref{sec:preliminaries} \\
$h,\allowbreak H$; $n,\allowbreak N$ & Head index and count across all layers, and utterance index and number of fitting utterances. & --- & Secs.~\ref{sec:preliminaries}, \ref{sec:fit-modeling} \\
\rowcolor{black!5}
$\boldsymbol R$ & Full attention logits before softmax. & $[h],(n)$ & Sec.~\ref{sec:preliminaries} \\
$\boldsymbol A,\allowbreak \boldsymbol a_s$ & Text attention matrix and its row at speech~step~$s$. & $[h],(n)$ & Sec.~\ref{sec:preliminaries} \\
\noalign{\vskip 5pt}
\rowcolor{black!10}
\multicolumn{4}{@{}l@{}}{\textbf{Attention modeling and fitting}}\\*
\rowcolor{black!5}
$z_s$ & Latent intrinsic alignment state (text position) at speech step $s$. & $[h],(n)$ & Sec.~\ref{sec:fit-modeling} \\
$\boldsymbol z$ & Latent alignment path with $S$ speech steps. & $[h],(n)$ & Eq.~\eqref{eq:fit-paths} \\
\rowcolor{black!5}
$\mathcal P_{S,T}$ & Admissible complete paths for $S$ speech and $T$ text tokens. & --- & Eq.~\eqref{eq:fit-paths} \\
$\boldsymbol\theta$ & Fitted parameters of a head's~GMM-HMM. & $[h]$ & Eq.~\eqref{eq:fit-parameters} \\
\rowcolor{black!5}
$\rho(m)$ & Probability of state increment $m$. & $[h]$ & Sec.~\ref{sec:fit-modeling} \\
$q,\allowbreak G,\allowbreak \pi_k$ & Reference distribution, normalized Gaussian component, and component weight ($k=0,1,2$). & $[h]$ for $q,\pi_k$ & Sec.~\ref{sec:fit-modeling}, Eq.~\eqref{eq:fit-mixture} \\
\rowcolor{black!5}
$\alpha,\allowbreak \beta;\allowbreak c_1,\allowbreak c_2$ & Moving-component endpoint offsets and stationary-component offsets. & $[h]$ & Eq.~\eqref{eq:fit-moving-mean}, App.~\ref{app:fit-parameters} \\
$\sigma_{0,L},\allowbreak \sigma_{0,R};\allowbreak \sigma_1,\allowbreak \sigma_2$ & Gaussian widths of moving ($L$, $R$) and stationary ($1$, $2$) components. & $[h]$ & Sec.~\ref{sec:fit-modeling}, App.~\ref{app:fit-parameters} \\
\rowcolor{black!5}
$e_s(z),\allowbreak \boldsymbol e_s$ & KL emission score for state $z$ at speech~step~$s$ and vector over candidate~states. & $[h],(n)$ & Eq.~\eqref{eq:fit-emission} \\
$v_s(z),\allowbreak \boldsymbol v_s$ & Best prefix score ending at state~$z$ after $s$ speech steps and vector over candidate~states. & $[h],(n)$ & Eq.~\eqref{eq:fit-viterbi} \\
\rowcolor{black!5}
$\ell(\boldsymbol z,\boldsymbol A;\boldsymbol\theta)$ & Score of path $\boldsymbol z$ for attention $\boldsymbol A$, under a head's GMM-HMM parameters~$\boldsymbol\theta$. & --- & Eq.~\eqref{eq:fit-path-score} \\
$K(\boldsymbol A;\boldsymbol\theta)$ & Normalizing constant over paths for attention $\boldsymbol A$, under a head's GMM-HMM parameters~$\boldsymbol\theta$. & --- & Eq.~\eqref{eq:fit-partition} \\
\rowcolor{black!5}
$P_{\boldsymbol\theta}(\boldsymbol z\mid\boldsymbol A)$ & Conditional probability of path $\boldsymbol z$ given attention $\boldsymbol A$, under a head's GMM-HMM parameters~$\boldsymbol\theta$. & --- & Eq.~\eqref{eq:fit-path-posterior} \\
$\nu(\boldsymbol z)$ & Auxiliary probability assigned to path~$\boldsymbol z$. & $[h],(n)$ & Eq.~\eqref{eq:fit-estep-paths} \\
\rowcolor{black!5}
$\gamma_{s,z}$ & E-step probability of state $z$ at speech~step~$s$. & $[h],(n)$ & Eq.~\eqref{eq:fit-estep-marginals} \\
$\mathcal L_{\mathrm{HMM}},\allowbreak\operatorname{Reg}(\boldsymbol\theta)$ & Regularized HMM fitting objective and parameter regularizer. & --- & Eqs.~\eqref{eq:fit-training-objective}, \eqref{eq:fit-regularizer} \\
\rowcolor{black!5}
$\mathcal C$ & Candidate head set. & --- & App.~\ref{app:fit-selection} \\
$\mathrm{RS}$ & Head ranking score averaged over speech rows in the validation set. & $[h]$ & Eq.~\eqref{eq:fit-ranking} \\
\rowcolor{black!5}
$D_{\mathrm H}^2(\boldsymbol a,\boldsymbol b)$ & Squared Hellinger distance between categorical distributions $\boldsymbol a$ and~$\boldsymbol b$. & --- & Eq.~\eqref{eq:fit-hellinger} \\
\noalign{\vskip 5pt}
\rowcolor{black!10}
\multicolumn{4}{@{}l@{}}{\textbf{Online attention control}}\\*
\rowcolor{black!5}
$\hat z_s$ & Online inferred alignment state maximizing the Viterbi scores at speech~step~$s$. & $[h],(n)$ & Eq.~\eqref{eq:aci2-state-selection} \\
$\boldsymbol w_s$ & Soft mask at speech~step~$s$. & $[h],(n)$ & Eq.~\eqref{eq:aci2-soft-mask} \\
\rowcolor{black!5}
$\lambda,\allowbreak\tau$ & Mask suppression strength and plateau threshold. & --- & Eq.~\eqref{eq:aci2-soft-mask} \\
$\widetilde{\boldsymbol a}_s$ & Controlled text attention row at speech~step~$s$. & $[h],(n)$ & Eq.~\eqref{eq:aci2-controlled-attention} \\
\rowcolor{black!5}
$A_{s,j}^{\mathrm{full}}$ & Original attention probability assigned to full-sequence key $j$ at speech~step~$s$. & $[h],(n)$ & Eq.~\eqref{eq:aci2-full-from-logits} \\
$\widetilde{\boldsymbol a}_s^{\mathrm{full}}$ & Controlled attention row over all available keys at speech~step~$s$. & $[h],(n)$ & Eq.~\eqref{eq:aci2-full-attention} \\
\rowcolor{black!5}
$\mathcal H$ & Set of alignment heads selected for attention control (layer-local in Alg.~\ref{alg:aci2-backend}). & --- & App.~\ref{app:aci2-backend}, Alg.~\ref{alg:aci2-backend} \\
\noalign{\vskip 5pt}
\rowcolor{black!10}
\multicolumn{4}{@{}l@{}}{\textbf{Streaming extension}}\\*
\rowcolor{black!5}
$i(s),\allowbreak j(t)$ & Positions in the interleaved sequence of speech token $y_s$ and text token~$x_t$. & $(n)$ & App.~\ref{app:fit-layouts} \\
$V_s$ & Number of text tokens visible at speech~step~$s$. & $(n)$ & Eq.~\eqref{eq:fit-visible-text} \\
\rowcolor{black!5}
$M$ & Maximum state advance per speech step. & --- & App.~\ref{app:fit-layouts} \\
\noalign{\vskip 5pt}
\rowcolor{black!10}
\multicolumn{4}{@{}l@{}}{\textbf{Alignment calibration}}\\*
\rowcolor{black!5}
$T'$ & Number of text units at the chosen alignment granularity. & $(n)$ & Sec.~\ref{sec:alignment-calibration} \\
$\kappa_s,\bar\kappa_s,\hat\kappa_s,\kappa_s^{\mathrm{ref}}$ & Alignment coordinates estimated by each head, averaged across heads, constrained to be monotonic after calibration, and used as the reference. & $(n)$; $[h]$ for $\kappa_s$ & Sec.~\ref{sec:alignment-calibration} \\
\rowcolor{black!5}
$\boldsymbol o_s,\allowbreak\Delta_s$ & Head output vector and scalar correction to $\bar\kappa_s$. & $(n)$; $[h]$ for $\boldsymbol o_s$ & Sec.~\ref{sec:alignment-calibration} \\
$\omega$ & Lookahead steps in online alignment calibration. & --- & Sec.~\ref{sec:alignment-calibration} \\
\hline
\end{tabular}
\par\smallskip
\noindent\begin{minipage}{\linewidth}
\normalfont\footnotesize\raggedright
\textit{Notation conventions.}
Scalars use ordinary type ($a,A$), and vectors and matrices use bold type ($\boldsymbol a,\boldsymbol A$).
The symbol $\mathcal N$ denotes a Gaussian distribution.
The table lists base forms, with superscripts identifying heads ($[h]$) and utterances ($(n)$).
Omitted indices refer to an arbitrary fixed head or utterance.
\end{minipage}
\end{table*}
\clearpage

\setlength{\abovedisplayskip}{4pt plus 2pt minus 1pt}
\setlength{\belowdisplayskip}{4pt plus 2pt minus 1pt}
\setlength{\belowdisplayshortskip}{4pt plus 2pt minus 1pt}
\setlength{\textfloatsep}{10pt plus 2pt minus 2pt}

\section{Attention Modeling and Parameter Estimation}
\label{app:fit-details}

\subsection{Interpreting the ACI Path Objective}
\label{app:fit-aci}

ACI~\cite{wang2024aci} minimizes $\sum_s(\eta_{s}-z_s)^2$ over complete stay-or-advance paths, where $\eta_{s}=\sum_t tA_{s,t}$ is the attention-weighted mean text position at speech step $s$.
Let $\boldsymbol\eta=[\eta_{1},\ldots,\eta_{S}]$ collect these mean positions.
With fixed Gaussian width $\sigma>0$ and a uniform prior on $\mathcal P_{S,T}$, the log joint score (Eq.~\eqref{eq:hmm-factorization}) is
\begin{equation*}
    \log p(\boldsymbol\eta,\boldsymbol z)
    =-\frac{1}{2\sigma^2}\sum_s(\eta_{s}-z_s)^2+\mathrm{const},
\end{equation*}
where the constant is independent of the path.
Maximum-score decoding therefore recovers the squared-error minimizer with the same complete-path constraints.
For prefix decoding, equal stay and advance weights likewise contribute a path-independent constant at each prefix length.

To quantify the information lost by a mean, we use the squared Hellinger distance~\cite{hellinger1909neue} between $\boldsymbol a$ and $\boldsymbol b$:
\begin{equation}
    D_{\mathrm H}^2(\boldsymbol a,\boldsymbol b)=1-\sum_t\sqrt{a_tb_t}.
\label{eq:fit-hellinger}
\end{equation}
For any odd $T\geq3$, compare boundary-sink weights $\boldsymbol a=(\boldsymbol\delta_1+\boldsymbol\delta_T)/2$ against a centered peak $\boldsymbol b=\boldsymbol\delta_{(T+1)/2}$, where $\boldsymbol\delta_j\in\{0,1\}^T$ is the $j$-th standard basis vector.
Both share mean $(T+1)/2$ yet have maximal separation $D_{\mathrm H}^2(\boldsymbol a,\boldsymbol b)=1$ (approaching $1$ for strictly positive softmax rows), showing why mean-only summaries fail on attention sinks.

\subsection{State-Conditioned Reference Distributions}
\label{app:fit-parameters}

We parameterize the three-component reference distribution $q(t;z,T)$ from Section~\ref{sec:fit-modeling} using one moving alignment peak and two stationary boundary components that absorb left and right attention sinks.
For $T\geq2$, let $\alpha$ and $\beta$ denote the moving component's offsets inward from the left and right ends of the text, respectively.
Its mean at state $z$ is
\begin{equation}
    \mu_{0}(z,T)=1+\alpha+
    \frac{T-1-\alpha-\beta}{T-1}(z-1).
\label{eq:fit-moving-mean}
\end{equation}
The mean moves from $1+\alpha$ at the first state to $T-\beta$ at the last state.
Both offsets are initialized to zero, giving the identity mapping $\mu_{0}(z,T)=z$.
They are real-valued fitted parameters with a quadratic penalty that discourages large departures from zero.
For the stationary components, let $c_{1},c_{2}\geq0$ be offsets inward from the left and right ends, respectively, and define
\begin{equation*}
    \mu_{1}=1+c_{1},\qquad \mu_{2}(T)=T-c_{2}.
\end{equation*}

Let $\phi_{k}$ denote an unnormalized component score.
For ${k\in\{1,2\}}$, writing $\mu_k$ for $\mu_1$ or $\mu_2(T)$, use a Gaussian with mean $\mu_{k}$ and positive width $\sigma_{k}$:
\begin{equation*}
    \phi_{k}(t;z,T)
    =\exp\!\left[-\frac{(t-\mu_{k})^2}{2\bigl(\sigma_{k}\bigr)^2}\right].
\end{equation*}
The moving component has positive left and right widths $\sigma_{0,L}$ and $\sigma_{0,R}$ to accommodate asymmetric attention:
\begin{equation*}
    \phi_{0}(t;z,T)
    =\exp\!\left[-\frac{(t-\mu_{0}(z,T))^2}{2\sigma_{0}(t,z,T)^2}\right],
\end{equation*}
where $\sigma_{0}(t,z,T)$ equals $\sigma_{0,L}$ to the left of the mean and $\sigma_{0,R}$ otherwise, so the unnormalized kernel remains continuous at $t=\mu_{0}(z,T)$.
Each component is normalized over the text positions:
\begin{equation*}
    G_k(t;z,T;\boldsymbol\theta)=
    \frac{\phi_{k}(t;z,T)}{\sum_{j=1}^{T}\phi_{k}(j;z,T)}.
\end{equation*}
For $T=1$, the reference distribution is the unique categorical distribution on a single position.

For an arbitrary fixed head, the fitted parameter vector is
\begin{equation}
\begin{aligned}
    \boldsymbol\theta=\big[&\pi_0,\pi_1,\pi_2,
    \alpha,\beta,c_1,c_2,\\
    &\sigma_{0,L},\sigma_{0,R},\sigma_1,\sigma_2,
    \rho(0),\rho(1)\big].
\end{aligned}
\label{eq:fit-parameters}
\end{equation}
These parameters are shared across utterances.
The mixture weights and transition probabilities obey the normalization constraints in Section~\ref{sec:fit-modeling}.

The regularizer is
\begin{equation}
\begin{aligned}
    \operatorname{Reg}(\boldsymbol\theta)
    ={}&\lambda_{\mathrm{reg},a}(\alpha^2+\beta^2)
       +\lambda_{\mathrm{reg},c}(c_1^2+c_2^2)\\
    &+\lambda_{\mathrm{reg},s}(\sigma_1^2+\sigma_2^2)
       +\tfrac12\lambda_{\mathrm{reg},0}(\sigma_{0,L}^2+\sigma_{0,R}^2).
\end{aligned}
\label{eq:fit-regularizer}
\end{equation}
These four nonnegative coefficients penalize the moving and stationary offsets and widths, anchoring component means and discouraging diffuse components.

\subsection{KL Emission Scores and Exact Path Inference}
\label{app:fit-inference}

Given per-step KL emission scores, this subsection defines the resulting posterior over admissible monotonic paths and the exact dynamic-programming recursions used for fitting and decoding.
To keep reverse KL numerically finite on observed attention rows, emission scoring evaluates a smoothed copy $\max\{A_{s,t},\epsilon\}/\sum_{u=1}^{T}\max\{A_{s,u},\epsilon\}$ with $\epsilon=10^{-6}$, while attention control uses the unsmoothed row in Eq.~\mbox{\eqref{eq:aci2-controlled-attention}}.
For a complete path $\boldsymbol z\in\mathcal P_{S,T}$, its score, normalizing constant, and conditional probability are
\begin{align}
    \ell(\boldsymbol z,\boldsymbol A;\boldsymbol\theta)
    &=\sum_{s=1}^{S}e_s(z_s)+\sum_{s=2}^{S}\log\rho(z_s-z_{s-1}), \label{eq:fit-path-score}\\
    K(\boldsymbol A;\boldsymbol\theta)
    &=\sum_{\boldsymbol u\in\mathcal P_{S,T}}\exp\!\bigl[\ell(\boldsymbol u,\boldsymbol A;\boldsymbol\theta)\bigr], \label{eq:fit-partition}\\
    P_{\boldsymbol\theta}(\boldsymbol z\mid\boldsymbol A)
    &=\frac{\exp\!\bigl[\ell(\boldsymbol z,\boldsymbol A;\boldsymbol\theta)\bigr]}{K(\boldsymbol A;\boldsymbol\theta)}. \label{eq:fit-path-posterior}
\end{align}
The emissions and transitions are evaluated at $\boldsymbol\theta$, using lengths $S^{(n)},T^{(n)}$ for fitting utterance $n$.

\noindent\textit{Proposition 1 (well-defined path distribution):}
For finite component parameters, positive widths and transition probabilities, and a nonempty finite admissible path set, ${0<K(\boldsymbol A;\boldsymbol\theta)<\infty}$ under either KL direction.
Thus Eq.~\eqref{eq:fit-path-posterior} defines a conditional distribution over paths.

\noindent\textit{Proof:}
The observed and reference distributions are positive on their finite support, so both KL divergences are finite.
Each admissible transition has finite log weight, making every admissible path score finite.
The normalizing constant is a nonempty finite sum of positive finite terms, which normalizes the exponentiated path scores.\hfill$\square$

For a given head and utterance, let $f_{s,z}$ and $g_{s,z}$ denote forward and backward log scores.
Using $\operatorname{LSE}$ for the log-sum-exp operator and $m$ for a state increment, the recursions are
\begin{align}
    f_{s,z}&=e_s(z)+\operatorname{LSE}_{m\in\{0,1\}}
    [f_{s-1,z-m}+\log\rho(m)],\label{eq:fit-forward-recursion}\\
    g_{s,z}&=\operatorname{LSE}_{m\in\{0,1\}}
    [\log\rho(m)+e_{s+1}(z+m)+g_{s+1,z+m}].\notag
\end{align}
Initialize $f_{1,1}=e_1(1)$ and $g_{S,T}=0$, with other boundary entries and invalid transitions equal to $-\infty$.
The log normalizing constant and state posterior then follow as
\begin{align*}
    \log K(\boldsymbol A;\boldsymbol\theta)&=f_{S,T},\\
    \gamma_{s,z}&=\exp(f_{s,z}+g_{s,z}-f_{S,T}).
\end{align*}
Replacing log-sum-exp with a maximum recovers the Viterbi recursion in Eq.~\eqref{eq:fit-viterbi}.
Initialize $v_1(1)=e_1(1)$, with all other initial entries and invalid predecessors equal to $-\infty$.
Backtracking from $(S,T)$ gives the offline Viterbi path.
Dynamic programming takes $O(ST)$ time per head given the local scores.

\noindent\textit{Transition probabilities on complete paths:}
Every path in $\mathcal P_{S,T}$ contains $T-1$ advances and $S-T$ stays, giving
\begin{equation*}
    \sum_{s=2}^{S}\log \rho(z_s-z_{s-1})=(S-T)\log\rho(0)+(T-1)\log\rho(1).
\end{equation*}
The transition term is constant across complete paths of equal length, so it affects neither their posterior nor their Viterbi ordering.
With free endpoints or larger advances, transition probabilities can affect path ordering.
They also provide a duration prior that could be conditioned on text-token identity given sufficient fitting data.

\subsection{Generalized Expectation--Maximization}
\label{app:fit-optimization}

We derive the update for the fitting objective in Eq.~\mbox{\eqref{eq:fit-training-objective}}.

\noindent\textit{Variational bound:}
Write $\nu=\{\nu^{(n)}\}_{n=1}^{N}$ for a collection of distributions over the admissible paths of each fitting utterance.
The variational bound is
\begin{equation*}
\begin{aligned}
    B(\nu,\boldsymbol\theta)
    ={}&\frac1C\sum_n\mathbb E_{\nu^{(n)}}\!\left[
    \ell(\boldsymbol z,\boldsymbol A^{(n)};\boldsymbol\theta)
    -\log\nu^{(n)}(\boldsymbol z)\right]\\
    &-\operatorname{Reg}(\boldsymbol\theta).
\end{aligned}
\end{equation*}
Substituting the log path probability
\begin{equation*}
    \log P_{\boldsymbol\theta}(\boldsymbol z\mid\boldsymbol A^{(n)})
    =\ell(\boldsymbol z,\boldsymbol A^{(n)};\boldsymbol\theta)-\log K(\boldsymbol A^{(n)};\boldsymbol\theta)
\end{equation*}
into the KL divergence gives
\begin{equation*}
    -B(\nu,\boldsymbol\theta)-\mathcal L_{\mathrm{HMM}}(\boldsymbol\theta)
    =\tfrac1C\!\sum_n D_{\mathrm{KL}}\!\left(\nu^{(n)}\Vert P_{\boldsymbol\theta}(\cdot\mid\boldsymbol A^{(n)})\right)\geq0.
\end{equation*}
Equality holds when each $\nu^{(n)}$ equals the current path posterior.

\noindent\textit{GEM update:}
The exact E-step gives the path posteriors and state marginals:
\begin{align}
    \nu^{(n),\mathrm{old}}(\boldsymbol z)
    &=P_{\boldsymbol\theta^{\mathrm{old}}}(\boldsymbol z\mid\boldsymbol A^{(n)}),\label{eq:fit-estep-paths}\\
    \gamma_{s,z}^{(n)}
    &=\sum_{\boldsymbol u:\,u_s=z}\nu^{(n),\mathrm{old}}(\boldsymbol u),\label{eq:fit-estep-marginals}
\end{align}
where the sum is over admissible complete paths.
The auxiliary objective is
\begin{equation}
    Q(\boldsymbol\theta\mid\boldsymbol\theta^{\mathrm{old}})
    =\frac1C\sum_n\mathbb E_{\nu^{(n),\mathrm{old}}}
    \ell(\boldsymbol z,\boldsymbol A^{(n)};\boldsymbol\theta)-\operatorname{Reg}(\boldsymbol\theta).
\label{eq:fit-auxiliary}
\end{equation}
For reverse KL, updating the mixture parameters reduces the loss in Eq.~\eqref{eq:fit-update}.
The transition contribution is the posterior-weighted log probability of the state increments, evaluated using expected transition counts.
Each observed attention row receives equal weight in the objective.
The standard GEM sufficient condition is to choose parameters $\boldsymbol\theta^{\mathrm{new}}$ satisfying
\begin{equation*}
    Q(\boldsymbol\theta^{\mathrm{new}}\mid\boldsymbol\theta^{\mathrm{old}})
    \geq Q(\boldsymbol\theta^{\mathrm{old}}\mid\boldsymbol\theta^{\mathrm{old}}).
\end{equation*}
Since the posterior entropy is fixed during this update, the bound gives
\begin{equation*}
\begin{aligned}
    \mathcal L_{\mathrm{HMM}}(\boldsymbol\theta^{\mathrm{new}})
    &\leq -B(\nu^{\mathrm{old}},\boldsymbol\theta^{\mathrm{new}})\\
    &\leq -B(\nu^{\mathrm{old}},\boldsymbol\theta^{\mathrm{old}})
    =\mathcal L_{\mathrm{HMM}}(\boldsymbol\theta^{\mathrm{old}}).
\end{aligned}
\end{equation*}
This sufficient condition holds for either KL direction.
Our implementation uses $Q$ to propose updates and accepts them whenever $\mathcal L_{\mathrm{HMM}}(\boldsymbol\theta^{\mathrm{new}})\leq \mathcal L_{\mathrm{HMM}}(\boldsymbol\theta^{\mathrm{old}})$, including when $Q$ decreases.
Each head performs acceptance, rollback, and stopping independently.

\subsection{Forward-KL Fitting}
\label{app:fit-forward}

The alternative emission score is
\begin{equation*}
    e_{\mathrm F,s}(z)=-D_{\mathrm{KL}}\!\left(\boldsymbol a_{s}\Vert q(\cdot;z,T)\right).
\end{equation*}
The E-step and acceptance check remain unchanged, while the M-step must handle the logarithm of the mixture $q(\cdot;z,T)$ by introducing component responsibilities to form a tractable Jensen surrogate.
Under the old parameters, define the component responsibility as
\begin{equation*}
    \gamma_{\mathrm F,z,t,k}^{(n),\mathrm{old}}
    =\frac{\pi_{k}^{\mathrm{old}}G_k(t;z,T^{(n)};\boldsymbol\theta^{\mathrm{old}})}
    {q^{\mathrm{old}}(t;z,T^{(n)})}.
\end{equation*}
It gives component $k$'s conditional probability for position $t$ at state $z$, and the numerical update reduces
\begin{equation*}
\begin{split}
    {L}_{\mathrm F}(\boldsymbol\theta)=-\frac1C
    \sum_{n,s,z,t,k}&\gamma_{s,z}^{(n)}A_{s,t}^{(n)}
    \gamma_{\mathrm F,z,t,k}^{(n),\mathrm{old}}\\
    &\cdot\log\!\left[\pi_{k}G_k(t;z,T^{(n)};\boldsymbol\theta)\right]\\
    &+\operatorname{Reg}(\boldsymbol\theta).
\end{split}
\end{equation*}
This follows by applying Jensen's inequality to the log mixture probability using the component responsibilities as weights, and dropping terms independent of the updated parameters.
Reducing it with fixed responsibilities improves the mixture part of the auxiliary objective in Eq.~\eqref{eq:fit-auxiliary}.
Both KL directions use the GEM auxiliary objective in Eq.~\eqref{eq:fit-auxiliary} and the same acceptance check on $\mathcal L_{\mathrm{HMM}}$.

\subsection{Validation and Head Selection}
\label{app:fit-selection}

Head selection proceeds in two stages: we first filter for heads whose fitted moving component is substantial and localized, and then rank the surviving candidates by how accurately their decoded trajectories explain validation attention.
Specifically, with minimum moving-component weight $\pi_{\min}=0.8$ and maximum mean variance $\sigma_{\max}^2=16.5$ across all models and input modes, the candidate set is
\begin{equation*}
    \mathcal C=\{h:\pi_{0}^{[h]}\geq\pi_{\min},\ \tfrac12\bigl[(\sigma_{0,L}^{[h]})^2+(\sigma_{0,R}^{[h]})^2\bigr]\leq\sigma_{\max}^2\}.
\end{equation*}
For each $h\in\mathcal C$ and validation utterance $n$, decode the offline Viterbi path
\begin{equation*}
    \boldsymbol z^{[h],(n),*}
    =\arg\max_{\boldsymbol z\in\mathcal P_{S^{(n)},T^{(n)}}}
    \ell(\boldsymbol z,\boldsymbol A^{[h],(n)};\boldsymbol\theta^{[h]}),
\end{equation*}
using the KL score with which the model was fitted.
Evaluate the discrepancy between each observed attention row and its reference distribution along this path:
\begin{equation}
    \mathrm{RS}^{[h]}=\frac{\sum_{n,s}D_{\mathrm H}^2\!\left(\boldsymbol a_{s}^{[h],(n)},q^{[h]}(\cdot; z_{s}^{[h],(n),*},T^{(n)})\right)}{\sum_n S^{(n)}}.
\label{eq:fit-ranking}
\end{equation}
Here $D_{\mathrm H}^2$ is defined in Eq.~\eqref{eq:fit-hellinger}, and $\mathrm{RS}^{[h]}$ averages this distance over speech rows in the validation set.
Candidates are ranked by increasing $\mathrm{RS}^{[h]}$.
Squared Hellinger is symmetric and bounded, providing the same evaluation scale for forward- and reverse-KL fits while preserving each fit's own decoded path.
The ranking measures how well a head's inferred trajectory and reference distributions explain its attention.

The validation set serves only for fit assessment and head selection, whereas inference evaluation uses separate data.

\subsection{Text Visibility and State Advances}
\label{app:fit-layouts}

With streaming text input, speech generation starts from a text prefix~\cite{hu2026qwen3tts,casanova2026voicechattts}, reducing latency for applications such as full-duplex dialogue~\cite{defossez2024moshi,balam2026voicechat}.
Text and speech tokens may interleave (e.g., $[x_1,y_1,x_2,y_2,\ldots]$), preserving order within each sequence.
Under causal masking, let $i(s)$ and $j(t)$ denote the positions of speech token $y_s$ and text token $x_t$, respectively.
The number of text tokens visible at speech step $s$ is
\begin{equation}
    V_s=\#\{t:j(t)<i(s)\},
\label{eq:fit-visible-text}
\end{equation}
where $\#$ denotes the number of elements in a set.
The visible text is therefore the prefix $[x_1,\ldots,x_{V_s}]$.
For $V_s\geq1$, the text attention row follows from the logits as
\begin{equation*}
    A_{s,t}=
    \frac{\exp R_{i(s),j(t)}}
    {\sum_{u=1}^{V_s}\exp R_{i(s),j(u)}},
    \qquad 1\leq t\leq V_s.
\end{equation*}
Thus $\boldsymbol a_s=[A_{s,1},\ldots,A_{s,V_s}]$ is a $V_s$-dimensional observation.
An offline $S\times T$ attention matrix stores zeros at invisible positions, and KL scores use only the visible support.

At step $s$, use the reference distribution $q(t;z,V_s)$ for ${1\leq t,z\leq V_s}$.
All three components use the current visible length in their means and normalization, with the right component describing mass near the end of the current text prefix.
The KL emission score is
\begin{equation*}
    e_s(z)=-D_{\mathrm{KL}}\!\left(q(\cdot;z,V_s)\,\Vert\,\boldsymbol a_s\right).
\end{equation*}
The same construction applies to fitting utterance $n$ with visibility $V_{s}^{(n)}$, including forward-KL responsibilities on this support.
For offline complete-path inference, restrict $\mathcal P_{S,T}$ further to paths satisfying $z_s\leq V_s$ at every modeled step and use these step-specific emission scores in the same path normalization and GEM objectives.
The final text length specifies the endpoint of an offline complete path.
Online reference distributions and control depend only on the currently visible text prefix.
Steps with no visible text are omitted from alignment inference and receive no text attention control.
When such initial steps occur, initialize the alignment recursion at the first speech step with visible text and count modeled steps from there for its boundary and feasibility conditions.

To accommodate differences in the duration of audio represented by each speech step, allow increments $m\in\{0,\ldots,M\}$, where $M$ is the maximum state advance per speech step.
The endpoint feasibility condition becomes $T-1\leq M(S-1)$, with additional restrictions from text visibility when applicable.
The same recursions operate on the expanded predecessor set with transition probabilities $\rho(m)$, requiring $O(MST)$ dynamic-programming work.
When $M>1$, increment counts can vary between paths, allowing transition probabilities to influence complete-path inference.

\section{Online Attention Control}
\label{app:aci2-details}

\subsection{Online State Inference with Full or Streaming Text Input}
\label{app:aci2-online}

Online control requires an alignment estimate from the attention rows observed so far.
Update the Viterbi score vector $\boldsymbol v_s$ using Eq.~\eqref{eq:fit-viterbi} as each text attention row becomes available.
Initialize $v_1(1)=e_1(1)$ and $v_1(z)=-\infty$ for $z\ne1$, and assign $-\infty$ to invalid predecessors.
The online state is given by Eq.~\eqref{eq:aci2-state-selection}.
During generation, a prefix path may end at any visible text position.
Each candidate path is monotonic, but successive maximizing endpoints can move backward or differ from the offline path obtained by backtracking.
Each head uses its current row to update its own scores and select the reference distribution that controls that row.
Alternatively, the online state can be selected from the causal forward log scores in Eq.~\eqref{eq:fit-forward-recursion}, $\hat z_s=\arg\max_{z} f_{s,z}$.
Across bilingual evaluations spanning multiple model families and input modes, forward-argmax decoding yields average error rates close to online Viterbi, with gains varying by model and input mode and no consistent cross-benchmark advantage.
We therefore retain online Viterbi as the default online estimator.

With streaming text input, Eq.~\eqref{eq:aci2-state-selection} ranges over $1,\ldots,V_s$, Eq.~\eqref{eq:aci2-soft-mask} uses $q(\cdot;\hat z_s,V_s)$ on the same support, and the normalization in Eq.~\eqref{eq:aci2-controlled-attention} sums over $u=1,\ldots,V_s$.
Inference and control begin when text first becomes visible (Appendix~\ref{app:fit-layouts}).
As the prefix grows, new entries start at $-\infty$ and become reachable via transitions $m\in\{0,\ldots,M\}$.

\subsection{Attention Normalization}
\label{app:aci2-normalization}

The text attention row is conditional on attending to text, whereas the full attention row also assigns mass to other keys.
Using the positions in the interleaved text and speech sequence $i(s)$ and $j(t)$ from Appendix~\ref{app:fit-layouts} and writing $\boldsymbol r_{i(s),1:i(s)}=[R_{i(s),1},\ldots,R_{i(s),i(s)}]$, the full attention probabilities follow directly from the logits:
\begin{equation}
    A_{s,j}^{\mathrm{full}}
    =\operatorname{softmax}\!\left(\boldsymbol r_{i(s),1:i(s)}\right)_j,
    \qquad 1\leq j\leq i(s).
\label{eq:aci2-full-from-logits}
\end{equation}
For the sequence in the main text, where all text tokens precede the speech tokens, we have $i(s)=T+s$, $j(t)=t$, and $V_s=T$.
For $V_s\geq1$, conditioning on the visible text gives
\begin{equation*}
    A_{s,t}
    =\frac{A_{s,j(t)}^{\mathrm{full}}}
    {\sum_{u=1}^{V_s}A_{s,j(u)}^{\mathrm{full}}},
    \qquad 1\leq t\leq V_s.
\end{equation*}
After applying Eq.~\eqref{eq:aci2-controlled-attention} on this support, use
\begin{equation}
    \widetilde A_{s,j}^{\mathrm{full}}=
    \begin{cases}
    A_{s,j}^{\mathrm{full}}\dfrac{\widetilde A_{s,t}}{A_{s,t}},
    &j=j(t),\quad 1\leq t\leq V_s,\\[6pt]
    A_{s,j}^{\mathrm{full}},&\text{otherwise}.
    \end{cases}
\label{eq:aci2-full-attention}
\end{equation}
For positive attention probabilities, this is equivalent to adding the text-logit bias $\log\widetilde A_{s,t}-\log A_{s,t}$.
Because both conditional text rows sum to one, the update preserves the total text mass and yields a normalized full attention row.
For each alignment head, the controlled row $\widetilde{\boldsymbol a}_s^{\mathrm{full}}=[\widetilde A_{s,1}^{\mathrm{full}},\ldots,\widetilde A_{s,i(s)}^{\mathrm{full}}]$ weights the value vectors to produce the head output.

Finally, the soft-mask strength $\lambda\in[0,1)$ ensures well-posed renormalization in Eq.~\eqref{eq:aci2-controlled-attention} and smooth interpolation from uncontrolled attention.
Because every multiplier satisfies $1-\lambda\leq w_{s,t}\leq1$ for $\lambda<1$, the denominator remains strictly positive, and $\lambda=0$ recovers the original attention row.
Positions on the mask's plateau retain their original relative attention weights, while positions below the plateau receive graded suppression before normalization.

\subsection{Efficient Backend Integration}
\label{app:aci2-backend}

Recomputing alignment heads in a second attention pass after updating their HMM states would scan the dominant long-horizon speech key--value cache twice.
Because Eq.~\eqref{eq:aci2-full-attention} rescales only visible text probabilities while preserving total text mass and all non-text weights, non-text keys can be accumulated once before the control mask is known.

Algorithm~\ref{alg:aci2-backend} summarizes the fused attention step for one attention layer with query, key, and value tensors $\boldsymbol Q_s,\boldsymbol K,\boldsymbol V$, head dimension $d_k$, and layer-local alignment head set $\mathcal H$.
Uncontrolled heads in that layer run the standard fused backend once, while each alignment head $h\in\mathcal H$ accumulates non-text keys via tiled online softmax into $(\boldsymbol o_{\mathrm{non}}, \mathrm{lmax}_{\mathrm{non}}, \mathrm{esum}_{\mathrm{non}})$ (partial output, running maximum logit, and exponential sum) without materializing attention weights.
Over the $V_s$ visible text keys, it computes text logits $\boldsymbol r_{\mathrm{txt}}$, updates $\hat z_s$, builds $\boldsymbol w_s$, and applies the additive bias $\boldsymbol b=[b_{j(1)},\ldots,b_{j(V_s)}]$ with entries
\begin{equation}
    b_{j(t)}=\log w_{s,t}+\operatorname{LSE}(\boldsymbol r_{\mathrm{txt}})
        -\operatorname{LSE}(\boldsymbol r_{\mathrm{txt}}+\log\boldsymbol w_s),
\label{eq:aci2-backend-bias}
\end{equation}
which preserves the head's total text mass in logit space.
The biased text contribution $(\boldsymbol o_{\mathrm{txt}}, \mathrm{lmax}_{\mathrm{txt}}, \mathrm{esum}_{\mathrm{txt}})$ is then combined with $(\boldsymbol o_{\mathrm{non}}, \mathrm{lmax}_{\mathrm{non}}, \mathrm{esum}_{\mathrm{non}})$ via standard online-softmax rescaling, yielding an output mathematically equivalent to Eq.~\eqref{eq:aci2-full-attention} without rescanning speech history.

For long-horizon generation, storing per-tile partial outputs and normalizers in separate contiguous buffers reduces scattered reads during the final merge while remaining bit-exact.

\begin{algorithm}[t]
\caption{Fused ACI 2 attention for one layer at decoding step $s$}
\label{alg:aci2-backend}
\footnotesize
\begin{algorithmic}[1]
\raggedright
\setlength{\itemsep}{0.9pt}
\Require Layer tensors $\boldsymbol Q_s,\boldsymbol K,\boldsymbol V$, layer alignment heads $\mathcal H$, visible text keys $j(1{:}V_s)$, fitted HMMs, and previous scores $\{\boldsymbol v_{s-1}^{[h]}\}_{h\in\mathcal H}$
\Ensure Layer head outputs $\{\boldsymbol o_s^{[h]}\}$ and updated HMM scores $\{\boldsymbol v_s^{[h]}\}_{h\in\mathcal H}$
\If{$V_s=0$ or $\mathcal H=\varnothing$}
    \State Compute outputs $\{\boldsymbol o_s^{[h]}\}$ for all heads in the layer via standard fused attention
    \State \Return $\{\boldsymbol o_s^{[h]}\}$ and unchanged HMM scores
\EndIf
\State Compute outputs for uncontrolled heads $h\notin\mathcal H$ in the layer via standard fused attention once
\For{each alignment head $h\in\mathcal H$}
    \State Scan non-text key--value tiles with online softmax to obtain $(\boldsymbol o_{\mathrm{non}}, \mathrm{lmax}_{\mathrm{non}}, \mathrm{esum}_{\mathrm{non}})$
    \State Compute text logits $r_{\mathrm{txt},t}\gets\langle \boldsymbol Q_s^{[h]},\boldsymbol K_{j(t)}^{[h]}\rangle/\sqrt{d_k}$ for \mbox{$t=1{:}V_s$}
    \State Compute $\boldsymbol e_s$ from $\boldsymbol a_s=\operatorname{softmax}(\boldsymbol r_{\mathrm{txt}})$ over $1{:}V_s$ (Eq.~\eqref{eq:fit-emission})
    \If{$\boldsymbol v_{s-1}^{[h]}$ is uninitialized}
        \State Initialize $v_s^{[h]}(1)\gets e_s(1)$ and $v_s^{[h]}(z)\gets -\infty$ for $2\le z\le V_s$
    \Else
        \State Extend $\boldsymbol v_{s-1}^{[h]}$ with $-\infty$ for newly visible keys and update $\boldsymbol v_s^{[h]}$ over $m\in\{0,\ldots,M\}$ (Eq.~\eqref{eq:fit-viterbi})
    \EndIf
    \State Set $\hat z_s\gets\arg\max_z v_s^{[h]}(z)$
    \State Construct soft mask $\boldsymbol w_s$ on $1{:}V_s$ (Eq.~\eqref{eq:aci2-soft-mask})
    \State Compute text-key bias $\boldsymbol b$ (Eq.~\eqref{eq:aci2-backend-bias})
    \State Accumulate the biased text contribution $(\boldsymbol o_{\mathrm{txt}}, \mathrm{lmax}_{\mathrm{txt}}, \mathrm{esum}_{\mathrm{txt}})$ over $j(1{:}V_s)$
    \State Merge $(\boldsymbol o_{\mathrm{non}}, \mathrm{lmax}_{\mathrm{non}}, \mathrm{esum}_{\mathrm{non}})$ and $(\boldsymbol o_{\mathrm{txt}}, \mathrm{lmax}_{\mathrm{txt}}, \mathrm{esum}_{\mathrm{txt}})$ via online-softmax rescaling to obtain $\boldsymbol o_s^{[h]}$
\EndFor
\State \Return $\{\boldsymbol o_s^{[h]}\}$ and updated scores $\{\boldsymbol v_s^{[h]}\}_{h\in\mathcal H}$
\end{algorithmic}
\end{algorithm}

\section{Alignment Calibration}
\label{app:calibration}

\subsection{Common Coordinate for Physical Alignment}
\label{app:calibration-units}

Comparing physical alignment across TTS models requires a common text granularity.
We use English words and Chinese characters as the calibration prediction units, while each HMM uses states corresponding to the TTS model's text tokens.
The correspondence between the $T$ native tokens and $T'$ alignment units is established through their character spans.
After Viterbi decoding, each decoded token index is mapped to its corresponding alignment unit, giving the coordinate $\kappa_s^{[h]}$ at unit center $2t'-\tfrac12$ (or the average of unit centers when a token spans multiple units).

Separating each unit's start and end in the coordinate system gives silence its own interval along the trajectory.
MFA boundaries at this unit granularity define the reference trajectory by associating each unit's start and end times with their integer coordinates and interpolating in physical time.
Thus, every speech step receives a target, including steps within pauses, and the same representation supports both alignment supervision and synthesis progress tracking.

\subsection{Architecture and Training Configuration}
\label{app:calibration-features}
\label{app:calibration-training}

Offline and online calibration test how the availability of speech context affects the recovery of physical alignment.
For each TTS model, both variants use the four highest-ranked heads in its AFTER GMM-HMM ordering.
Their outputs are detached before per-head encoding, allowing gradients to update the calibrator while preserving the pretrained representations and fitted alignment model.
We standardize the head outputs ($\boldsymbol o_s^{[h]}$) and HMM coordinate estimates using training-set statistics.
A per-head linear projection with layer normalization and a Gaussian error linear unit activation maps each head's output (concatenated with its first temporal difference) to 64 dimensions, and a separate calibrator is trained for each model and configuration.
Concatenating the encoded head outputs with the standardized HMM coordinates (including temporal differences and deviations from the four-head mean) forms the per-step calibrator input.
The residual correction is added to the mean of the HMM coordinate estimates in the original coordinate scale.

Both calibrators use a two-layer LSTM sized below 1M total parameters, with 232 hidden units for the unidirectional online model and 137 per direction for the bidirectional offline model, followed by a two-layer MLP projecting to a scalar.
The absolute-position baseline takes only the concatenated head-output encodings and uses a matched two-layer unidirectional LSTM with 232 hidden units (also under 1M parameters).

We train the per-head encoders, LSTM network, and output MLP for 100 epochs with batch size 104 on the mixture of recorded and generated speech, selecting the best validation checkpoint.
We use AdamW~\cite{loshchilov2019adamw} with a cosine learning-rate schedule from $10^{-3}$ to $3\times 10^{-5}$, weight decay $10^{-2}$, and a gradient-clipping threshold of 1.
The $\ell_1$ alignment calibration loss excludes padded steps and averages first over valid steps within each utterance and then over utterances in the batch.

\subsection{Online Prediction and Boundary Recovery}
\label{app:calibration-decoding}
\label{app:calibration-scoring}

Online calibration trades a fixed lookahead of $\omega$ speech steps for additional speech context, finalizing the coordinate estimate for target step $s$ once step $s+\omega$ has been observed.
At that step, the calibrator applies its scalar correction to the target step's mean HMM coordinate $\bar\kappa_s$.
At utterance completion, the remaining steps ($s>S-\omega$) add the scalar correction from the final recurrent state to their respective mean HMM coordinates $\bar\kappa_s$, matching the $\min(s+\omega,S)$ prefix indexing in Section~\ref{sec:alignment-calibration}.
One speech step spans 80~ms for Qwen3-TTS, 40~ms for CosyVoice3, and 160~ms for VoxCPM2 and dots.tts, setting the lookahead durations in Fig.~\ref{fig:alignment_main}.

Word and character timestamps are recovered from the monotonic trajectory $\hat\kappa_{1:S}$ in Eq.~\eqref{eq:calibration-coordinate} by inverting the unit-boundary coordinate mapping from Appendix~\ref{app:calibration-units}.
Starting from coordinate zero at audio onset, we locate the first crossing of each integer boundary threshold and interpolate between the adjacent speech-step endpoints.
Any trailing boundaries still unreached at utterance completion are assigned to the audio endpoint.
The same decoding rule is used offline and online.

\section{Baseline Adaptation}
\label{app:evaluation-protocol}

\subsection[Head Selection and Window Width]{Head Selection and Window Width for ACI and LACI}
Following ACI~\cite{wang2024aci}, we rank heads for both baselines using entropy and alignment costs.
For each checkpoint and input mode, we extract attention under teacher forcing on the same validation recordings used to rank heads for ACI 2 in Section~\ref{sec:exp-fit}.
We use Qwen3-ForcedAligner~\cite{shi2026qwen3asr} to align each transcript to its recording and map the resulting timestamps to a reference text-token position at each speech step.
With streaming text input, we limit the reference position to the text available at that step and normalize the attention weights over the visible text tokens.

The entropy cost is the Shannon entropy of the attention weights over text tokens, averaged over speech steps.
The alignment cost measures how well a monotonic path follows both the head's attention and the reference alignment.
At each step, we compare the path position with the text position implied by the attention weights and with the reference token position, allowing a constant offset for the reference.
We average each cost over the validation utterances and rank heads by the mean of the two costs, lowest first.
Ties in the ranking are resolved by layer index and then by head index.

To choose the head count, we evaluate heads cumulatively in rank order on the shared development set (dev-hard) and pick the count minimizing the mean of English WER and Chinese CER across both seeds.
Following ACI, we set the window radius for head $h$ to $\rho_h = \operatorname{round}(8H_h)+1$ (in ACI's notation, where $H_h$ is the head's mean attention entropy).
We compute $H_h$ offline for each checkpoint and input mode by averaging the head's attention entropy over speech steps within each utterance and then across utterances.
The window includes the center token and up to $\rho_h-1$ visible tokens on each side.
ACI uses this window during synthesis and LACI uses it during recovery.
Its width stays fixed as we vary the number of heads.

\subsection[LACI Detection and Recovery]{LACI Detection and Recovery}

We implement LACI~\cite{wang2026laci} following its attention-based failure detection, rollback, and temporary ACI control.
The LACI paper leaves several detector and recovery parameters unspecified, so we tune these settings through generation and trace-based validation.
Table~\mbox{\ref{tab:laci-settings}} summarizes the selected configurations.
For Long-TTS-Eval, we group text into eight-token bins and require 0.35 of the expected bin duration to mark a bin covered.
On short Seed-TTS-Eval utterances, an eight-token bin can span most of the sentence, allowing partial coverage to trigger completion before the ending is spoken.
We therefore use two-token bins and lower the coverage ratio to 0.25 so brief bin visits are not flagged as omissions.
On Seed-TTS-Eval, we also require attention to stay on the final token for eight steps after final-bin coverage so the ending finishes.
Each dataset shares its settings across models and input modes.

\begin{table}[!t]
\caption{LACI settings by evaluation dataset.}
\label{tab:laci-settings}
\centering\footnotesize
\renewcommand{\arraystretch}{0.93}
\setlength{\tabcolsep}{3pt}
\begin{tabular*}{\columnwidth}{@{\extracolsep{\fill}}lcc@{}}
\toprule
Setting & Long-TTS-Eval & Seed-TTS-Eval \\
\midrule
Bin width (text tokens) & \tabnum{0}{8} & \tabnum{0}{2} \\
Coverage / expected duration & \tabnum{0.00}{0.35} & \tabnum{0.00}{0.25} \\
Stall / expected duration & \tabnum{0}{4} & \tabnum{0}{4} \\
Initial pace (steps/token) & \tabnum{0}{3} & \tabnum{0}{3} \\
Pace history (completed bins) & \tabnum{0}{5} & \tabnum{0}{5} \\
Maximum recovery attempts & \tabnum{0}{3} & \tabnum{0}{3} \\
Final-token attention required & No & Yes \\
Completion wait (steps) & \tabnum{0}{0} & \tabnum{0}{8} \\
Anchor limited to covered text & No & Yes \\
\bottomrule
\end{tabular*}
\end{table}

Expected bin duration is the bin's token count multiplied by the estimated prediction steps per token, initialized at three and updated from the median duration of the five preceding completed bins.
Recovery restores the generation prefix and alignment history, changes the sampling seed, and applies the ACI hard window until generation passes the original detection step.
For Seed-TTS-Eval, the window's initial position is restricted to the covered text prefix.
With streaming text input, rollback also restores the text-input cursor, attention cache, audio-token history, and sampling state so that replay follows the same text-arrival schedule.
Coverage-based completion requires the complete target text to be visible.
CosyVoice3 uses its native text segmentation, with control and recovery applied within each synthesis request.
The ACI 2 + LACI combination uses ACI 2's selected alignment heads and the Long-TTS-Eval detection settings, maintains ACI 2's soft attention mask during generation and replay, and retains the model's native termination condition, which yields more stable long-form generation by avoiding premature coverage-triggered stopping under ACI 2.

\end{document}